\documentclass[11pt]{article}
\usepackage[T1]{fontenc}
\usepackage{amsmath,amssymb,amsthm,mathtools}
\usepackage{newtxtext,newtxmath}
\usepackage[margin=1.1in]{geometry}
\usepackage{microtype,booktabs,array,tabularx,graphicx,enumitem}
\usepackage[dvipsnames]{xcolor}
\usepackage{tikz}
\usetikzlibrary{arrows.meta,calc,positioning,patterns}
\usepackage{caption,placeins}
\usepackage{xurl}
\usepackage[colorlinks,linkcolor=MidnightBlue,citecolor=blue,urlcolor=blue,
            pdfdisplaydoctitle,bookmarksnumbered]{hyperref}
\newtheorem{theorem}{Theorem}
\newtheorem{lemma}[theorem]{Lemma}
\newtheorem{fact}[theorem]{Fact}
\newtheorem{corollary}[theorem]{Corollary}

\theoremstyle{definition}

\theoremstyle{remark}

\setlist{itemsep=2pt,topsep=4pt}
\allowdisplaybreaks[2]
\date{}
\author{Avah Banerjee\\[3pt]
  \normalsize Semiqlassical, Inc.}
\hypersetup{pdfauthor={Avah Banerjee}}
\newcommand{\papertitle}{Resolving the Disjoint-Path Gossip Time of Square Grids\texorpdfstring{\\}{ }up to an Additive Constant}
\hypersetup{pdftitle={\papertitle}}
\newcommand{\Grid}[2]{\operatorname{Gr}(#1\times #2)}
\newcommand{\Board}[2]{\operatorname{Q}(#1\times #2)}
\newcommand{\vdp}{R_2}
\newcommand{\edp}{R_2^{\mathrm E}}
\newcommand{\load}{\operatorname{load}}
\newcommand{\ceil}[1]{\lceil #1\rceil}
\newcommand{\floor}[1]{\lfloor #1\rfloor}
\newcommand{\bits}{\{0,1\}}
\newcommand{\xor}{\mathbin{\oplus}}
\title{\papertitle}
\begin{document}
\maketitle
\begin{abstract}
How many rounds can we save on a square grid by allowing simultaneous
calls to cross? Each vertex starts with one item and must learn every
item. In one round the endpoints of a path exchange everything they
know. Interior vertices learn nothing. Vertex-disjoint paths cannot
meet, whereas edge-disjoint paths may share interior vertices.
Previous bounds left room for crossings to save $\log_2\log_2 n$
rounds on an $n$-vertex square grid. We prove that they save at most
thirteen rounds for side length at least sixteen. With vertex-disjoint
paths the minimum time is
$\tfrac32\log_2 n-\log_2\log_2 n+O(1)$.
This answers the 1995 question of Hromkovi\v{c}, Klasing, St\"ohr
and Wagener and disproves the planar lower bound conjectured by
Hromkovi\v{c}, Klasing, Unger and Wagener.

The usual hypercube schedule sends half the vertices across the same
gap in a single round. We assign groups of these calls to different
rounds indexed by the leaves of a binary tree. Other vertices use
those rounds for local exchanges. Each round gives a non-crossing
matching, and the hypercube still completes gossip in minimum time.
We also bound the time on rectangles and on boards where only the
terminals, about a quarter of the vertices, send and receive items.
\end{abstract}


\section{Introduction}
Suppose each vertex of a network has one item of information. How many
rounds of communication does it take for every vertex to learn all the
items? This is the \emph{gossiping} problem. In \emph{broadcasting} only
one vertex has an item to share~\cite{HHL88}. For background on both
problems see the handbook chapter of Harutyunyan, Liestman, Peters and
Richards~\cite{HLPR13} and the monograph of Hromkovi\v{c} et al.~\cite{HKPRU05}.
In the telephone model a call joins two adjacent vertices. Here a single
call connects the ends of a path, regardless of its length. Its
endpoints exchange everything they know. Vertices along the way
learn nothing, so even a long path informs only its two endpoints.
Throughout, $\log$ denotes the logarithm to base two.

On a square grid two long calls can cross at an interior vertex
without sharing an edge. The two-way edge-disjoint paths model
(2EDP) allows this crossing. The two-way vertex-disjoint paths model
(2VDP) forbids it. Figure~\ref{fig:gossip} shows the difference on
nine vertices. Can this local restriction cost a growing number of
rounds as the grid grows?

In 1995 Hromkovi\v{c}, Klasing, St\"ohr and Wagener asked whether
2VDP gossip on an $n$-vertex square grid could improve on
$\tfrac32\log n$ by a term of order $\log\log n$~\cite[\S6,
item~1]{HKSW95}.\footnote{Section and result numbers for
\cite{HKSW95} refer throughout to the authors' preprint.}
For 2EDP, Hromkovi\v{c}, Klasing, Unger and Wagener~\cite{HKUW97}
saved the full $\log\log n$ term by interleaving several hypercubes.
Their paths could cross.

In 1997 Hromkovi\v{c} et al.\ conjectured that every planar graph
requires at least $\tfrac32\log n$ rounds in 2VDP~\cite[Problem~5.1]{HKUW97}.
That would force an unbounded penalty for forbidding crossings on
grids. We show that the penalty is at most thirteen rounds for square
grids of side at least sixteen.

\subsection{The square grid and the source of the saving}
Let $\Grid{R}{C}$ have $R$ rows and $C$ columns. Write $\vdp(G)$
and $\edp(G)$ for the minimum times in 2VDP and 2EDP, respectively.
For $n=M^2$, Hromkovi\v{c} et al.~\cite[Theorems 3.2(i) and 4.2(i)]{HKSW95}
proved
\begin{equation}\label{eq:baseline}
 \tfrac32\log n-\log\log n-4
 \ \le\ \vdp(\Grid{M}{M})\ \le\ \tfrac32\floor{\log n}+4 .
\end{equation}
The next result closes this gap up to an additive constant.
To our knowledge the question had remained open for over thirty years.

\begin{theorem}[Square grid]\label{thm:square}
For every integer $M\ge16$ and $n=M^2$,
\[
 \vdp(\Grid{M}{M}) < \tfrac32\log n-\log\log n+10 .
\]
\end{theorem}

\paragraph{Why a cut costs time.}
Split the grid between its middle columns. Only $M$ calls can cross
the cut per round, even in 2EDP. A crossing in round $t$ can carry
at most $2^{t-1}$ source items to at most $2^{T-t}$ eventual
destinations in a $T$-round schedule. Both counts follow by doubling.
Each side contains at least $n/3$ vertices, so the number of
ordered pairs from left to right gives $MT2^{T-1}\ge n^2/9$.
Taking logs with $M=\sqrt n$ gives
$T\ge\tfrac32\log n-\log T+1-\log 9$. For either optimum,
\eqref{eq:baseline} gives $T\le2\log n$ when $M\ge16$, so
$\log T\le1+\log\log n$. Thus $T\ge\tfrac32\log n-\log\log n-\log 9$.
Section~\ref{sec:lower} refines this count.

\paragraph{The cost of a smaller cell.}
Divide the square into a $K\times K$ array of cells, each with a
representative at its top left. Ignore rounding for now. Within each
cell, collect items along rows and then up the first column. Next,
gossip among the representatives along each row of cells and then
along each column. Finally reverse the collection to send all items
to every vertex. With a $\log K$-round schedule on each line of
representatives, the cost is
\[
 \underbrace{2\log(M/K)}_{\text{collect}}
 +\underbrace{2\log K}_{\text{rows and columns}}
 +\underbrace{2\log(M/K)}_{\text{disseminate}}
 =2\log n-2\log K .
\]
Doubling $K$ saves two rounds overall. What limits $K$ is the space left
to route calls. Each row of cells supplies a strip only $M/K$ rows
high. Calls spanning the same gap between consecutive representatives
need separate routes through that strip.

\paragraph{How to fit more representatives.}
The usual hypercube schedule puts $K/2$ calls over the middle gap
in one reflection. Thus $K/2\le M/K$ limits $K$ to order $\sqrt M$,
giving $\tfrac32\log n+O(1)$ rounds. Our schedule needs fewer than
$3K/(\log K+1)$ rows. For $K\ge\sqrt M$, the calls fit if
\[
 \frac{3K}{\log K+1}<\frac{6K}{\log M}\le\frac{M}{K},
 \qquad\text{that is,}\qquad K^2\le\frac{M\log M}{6}.
\]
Ignoring rounding, take equality for $M\ge64$. Then
$2\log K=\log M+\log\log M-\log 6$, so we save $\log\log n$
rounds up to a constant since $\log\log M=\log\log n-1$.

The next theorem supplies the schedule. Draw each call as an arc between
ordered points. A matching consists of calls with distinct endpoints
and is perfect if every point calls. Its \emph{load} is the largest number
of arcs over any gap between consecutive points.

\begin{theorem}[Line]\label{thm:line}
For every integer $T\ge1$ there exist $T$ perfect matchings of $2^T$
ordered points which complete gossip. Within each matching no two arcs
cross, and fewer than $3\cdot 2^T/(T+1)$ arcs pass over any one gap.
\end{theorem}

Each point can at most double its information in a round, so $T$
rounds are necessary. We keep this minimum by letting different
groups take their long calls at different times. While one group
calls across the middle gap, the others exchange items locally.
The tree in Section~\ref{sec:line} specifies exactly which partners
can meet without duplicating information.

\subsection{Consequences and other settings}
\paragraph{Planarity.}
The saving in Theorem~\ref{thm:square} grows without bound, ruling
out even the conjectured planar bound minus a constant. On the other
hand, every connected planar graph of order $n=M^2$ needs at least
$\tfrac32\log n-\log\log n-8$ rounds in 2VDP~\cite[Theorem 4.3(ii)]{HKSW95}.
For $M\ge16$, subtracting this from our upper bound shows that the square
grid takes fewer than $10+8=18$ rounds more than the fastest such graph.

\paragraph{Fixed terminals.}
Richards and Liestman~\cite{RL88} studied \emph{set-to-set gossiping},
in which each member of one set must learn all the items of another.
On our board the same set supplies and receives the items. These
\emph{terminals} lie at the intersections of even rows with even
columns of a $(2a-1)\times(2b-1)$ grid indexed from zero.
Only terminals may call, and only nonterminals may lie inside a call
path. The placement comes from a layout of data and auxiliary sites
in quantum error correction~\cite{BKS22}. Write $g(a,b)$ for the
minimum 2VDP time on this board.

\paragraph{Line load.}
Even allowing crossings, any schedule completing gossip in $T$ rounds
on $N=2^T$ points must put at least $N/(2T)$ arcs over the middle gap
in some round. Thus Theorem~\ref{thm:line} comes within a factor of
six of the least possible peak load.

\begin{table}[!htb]
\centering\small
\caption{Bounds at a glance. The first four rows give strict bounds on
vertex-disjoint gossip time. The last row bounds the minimum peak load over non-crossing
schedules of minimum duration. Its lower bound is inclusive.}
\label{tab:bounds}
\begin{tabular}{@{}lll@{}}
\toprule
Setting & Lower bound & Upper bound\\
\midrule
Square, $M\ge16$ & $\tfrac32\log n-\log\log n-4$ & $\tfrac32\log n-\log\log n+10$\\
Rectangle, $16\le R\le C$ & $D-\log(\log R+9)-3$ & $D-\log\log R+9$\\
Thin grid, $1\le R<16$ & $D-6.7$ & $D+5$\\
Board, $16\le a\le b$ & $F-5.81$ & $F+9$\\
Line, $N=2^T$, $T\ge1$ & $N/(2T)$ & $3N/(T+1)$\\
\bottomrule
\end{tabular}

\smallskip
\begin{minipage}{.94\linewidth}\small
On grids $n=RC$, $D=2\log n-\log R$ and $C\ge\max(R,2)$.
For a square $R=C=M$. On boards $k=ab$ and
$F=2\log k-\log a-\log\log a$. All time lower bounds hold in
2EDP as well.
\end{minipage}
\end{table}

\paragraph{Organization.}
Sections~\ref{sec:prelim} and~\ref{sec:related} give the model and
prior results. Section~\ref{sec:line} builds the line schedule.
Section~\ref{sec:grid} routes it on grids and boards.
Section~\ref{sec:lower} proves the lower bounds in Table~\ref{tab:bounds},
and Section~\ref{sec:conclusion} gives open problems.
Appendix~\ref{sec:board-example} traces a twelve-round schedule
with an alternative collection order. Appendix~\ref{sec:verification}
describes the scope of the formal verification.
\FloatBarrier

\section{Preliminaries}\label{sec:prelim}
\subsection{Gossip by disjoint paths}
\begin{figure}[!htb]
\centering
\begin{tikzpicture}[
  x=1.4cm,y=1.4cm,font=\small,
  site/.style={circle,draw=black!55,fill=white,line width=.6pt,
               minimum size=19pt,inner sep=0pt},
  endsite/.style={site,draw=#1,fill=#1,text=white,font=\small\bfseries},
  call/.style={draw=#1,line width=2.4pt},
  heading/.style={font=\small\bfseries},
  detail/.style={font=\footnotesize}]
\foreach \panel/\offset/\titletext/\note in {
  0/0/{(a) Initial items}/{9 vertices, 12 edges},
  1/3.85/{(b) Disjoint paths}/{Allowed in 2VDP and 2EDP},
  2/7.70/{(c) Crossing paths}/{Allowed only in 2EDP}}{
  \begin{scope}[shift={(\offset,0)}]
    \node[heading] at (1,2.62) {\titletext};
    \foreach \i in {0,1,2}
      \draw[black!35,line width=.65pt] (0,\i)--(2,\i) (\i,0)--(\i,2);
    \ifnum\panel>0
      \draw[call=MidnightBlue] (0,1)--(2,1);
    \fi
    \ifnum\panel=1
      \draw[call=BrickRed] (0,2)--(2,2);
    \fi
    \ifnum\panel=2
      \draw[call=BrickRed] (1,0)--(1,2);
    \fi
    \foreach \x/\y/\itemname in {
      0/2/A,1/2/B,2/2/C,0/1/D,1/1/E,2/1/F,0/0/G,1/0/H,2/0/I}
      \node[site] at (\x,\y) {\itemname};
    \ifnum\panel>0
      \foreach \x in {0,2} \node[endsite=MidnightBlue] at (\x,1) {DF};
    \fi
    \ifnum\panel=1
      \foreach \x in {0,2} \node[endsite=BrickRed] at (\x,2) {AC};
    \fi
    \ifnum\panel=2
      \foreach \y in {0,2} \node[endsite=BrickRed] at (1,\y) {BH};
      \draw[black,line width=.8pt] (1,1) circle[radius=12pt];
    \fi
    \node[detail] at (1,-.55) {\note};
  \end{scope}
}
\end{tikzpicture}
\caption{Two possible first rounds starting from (a). Only the filled
endpoints exchange items. The label DF means that both $D$ and $F$ are
known there. Even where the paths cross in (c), the double-ringed
vertex still knows only $E$.}
\label{fig:gossip}
\end{figure}
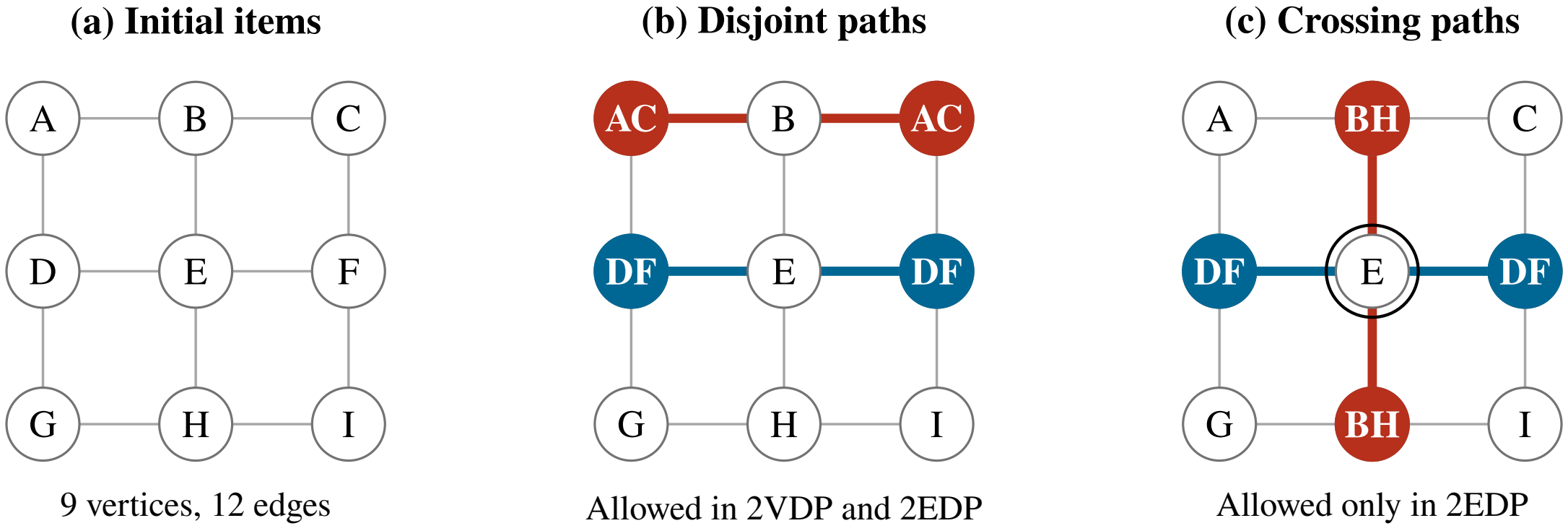

The grid $\Grid{R}{C}$ has one vertex $(i,j)$ at each intersection
of $R$ rows and $C$ columns. Rows run from $0$ to $R-1$ downwards,
columns from $0$ to $C-1$ to the right. Edges join horizontal
and vertical neighbors one step apart. In Figure~\ref{fig:gossip}(a)
each vertex of $\Grid{3}{3}$ starts with one letter, which also names it.
The goal is to get all nine letters to \emph{every} vertex in as few
rounds as possible.

In the two-way paths model of Hromkovi\v{c} et al.~\cite[\S1]{HKSW95},
each vertex of a finite connected graph $G$ starts with a distinct
item. A call along a simple path of positive length takes one round,
regardless of its length or the number of items exchanged. Both
endpoints keep everything they knew and learn everything the other
endpoint knew at the start of the round. Interior vertices learn
nothing from the call. The model counts opportunities to establish
connections and places no bound on message size.

\FloatBarrier

In \emph{2VDP} the paths in a round must be vertex-disjoint.
Panel (b) pairs $D$ with $F$ along the middle row and $A$ with $C$
along the top row. In (c) we keep the first call and replace the
second by a call down the middle column. The two paths now share
$E$ but no edge. In \emph{2EDP} the paths must be edge-disjoint,
so this crossing is allowed. Endpoints must still be distinct and
cannot lie inside another path~\cite[pp.~2--3]{HKUW97}.

Thus $E$ cannot make a call of its own in that round. The same
rule applies at a vertex with unused edges.

A \emph{terminal} is a vertex that starts with an item and must learn
every item. Only terminals can be endpoints, and the endpoint pairs
in each round form a matching. On a full grid every vertex is a
terminal. When we run gossip on a line of representatives only the
representatives act as terminals of that subproblem. On the board
of Section~\ref{sec:board}, the designated terminals are also
forbidden in path interiors, even if idle.
We write $\vdp(G)$ and $\edp(G)$ for the two full-graph optima.
The notation in~\cite{HKSW95} for $\vdp$ is $R^2$.

Over several rounds, a vertex can pass on items it has learned.
For example, if $F$ calls $I$ in the round after panel (b), then
$I$ learns $D$'s item without ever calling $D$.

An increasing sequence of exchanges from $u$ to $v$ consists of
vertices $u=w_0,\ldots,w_d=v$ and rounds $t_1<\cdots<t_d$ in which
$w_{i-1}$ calls $w_i$ at time $t_i$. The empty sequence is allowed
when $u=v$.

\begin{fact}\label{fact:time}
An item can travel from $u$ to $v$ if and only if there is a sequence
of exchanges from $u$ to $v$ in strictly increasing rounds. Reversing
a sequence of rounds which collects every item at $v$ broadcasts any
item held initially at $v$ to all the original sources.
\end{fact}
\begin{proof}
Follow a sequence of exchanges forward, retaining the item between
successive exchanges. Conversely, tracing the first receipt of the
item back through the transmitting partners gives such a sequence.
In a schedule of $T$ rounds, reversing the order puts the same calls
at times $T+1-t_d<\cdots<T+1-t_1$. Since each exchange is two-way,
an item at $v$ can follow them back to $u$.
\end{proof}
In particular, once a schedule works for distinct items, it works for
arbitrary sets of items initially placed at the same vertices. Each
item can be followed independently.

\subsection{Matchings on an ordered set}
Index the terminals on a line by $0,\ldots,N-1$. An arc $(a,b)$ has
$a<b$. Arcs $(a,b)$ and $(c,d)$ cross precisely when their endpoints
alternate, that is, $a<c<b<d$ or $c<a<d<b$. In a non-crossing
matching the two intervals are disjoint or strictly nested.
Gap $c$ lies between points $c$ and $c+1$, for $0\le c<N-1$.
For a matching $P$ put
\[
 \load_c(P)=\#\{(a,b)\in P:a\le c<b\},\qquad
 \load(P)=\max_{0\le c<N-1}\load_c(P).
\]
For $N=1$ there are no gaps and the load is zero.

\paragraph{Counting from the inside out.}
In a non-crossing matching an arc containing no other arc has
\emph{nesting depth} one. Every other arc has depth one greater
than the largest depth inside it. The depth counts the longest
nesting chain ending at that arc. All arcs of a chain span every
gap under its innermost arc, so no depth exceeds the load.
Conversely, the arcs over a fixed gap must be nested, since they
overlap and cannot cross. They form a chain of length $\load_c(P)$.
Thus the greatest depth equals the load.

\begin{figure}[!htb]
\centering
\begin{tikzpicture}[x=1.33cm,y=.78cm,font=\small]
\foreach \c/\w in {0/1,1/2,2/3,3/2,4/1,5/0,6/1}{
  \draw[black!32,densely dashed] (\c+.5,-.14)--(\c+.5,{\w+.22});
  \node at (\c+.5,-1.08) {$\c$};
  \node[MidnightBlue,font=\small\bfseries] at (\c+.5,-1.7) {\w};
}
\node[left] at (-.12,-1.08) {Gap $c$};
\node[left] at (-.12,-1.7) {$\load_c(P)$};
\draw[black!50] (0,0)--(7,0);
\foreach \a/\b/\d/\l in {0/5/3/2,1/4/2/1,2/3/1/0,6/7/1/0}{
  \draw[MidnightBlue,thick] (\a,0) .. controls (\a,{1.333*\d})
    and (\b,{1.333*\d}) .. (\b,0)
    node[midway,fill=white,inner sep=1pt] {$\d\,/\,\l$};
}
\foreach \i in {0,...,7}{
  \fill (\i,0) circle(1.8pt) node[below=2pt] {$\i$};
}
\node[above=2pt] at (5.8,2.94) {Depth / level};
\draw[black!60,-Stealth] (4.9,3.21)--(2.88,3.12);
\end{tikzpicture}
\caption{Gap $2$ lies under three nested calls. Each arc shows its
nesting depth and routing level. The two innermost calls can use the
terminal row, and the outermost call needs two additional rows.}
\label{fig:nesting}
\end{figure}
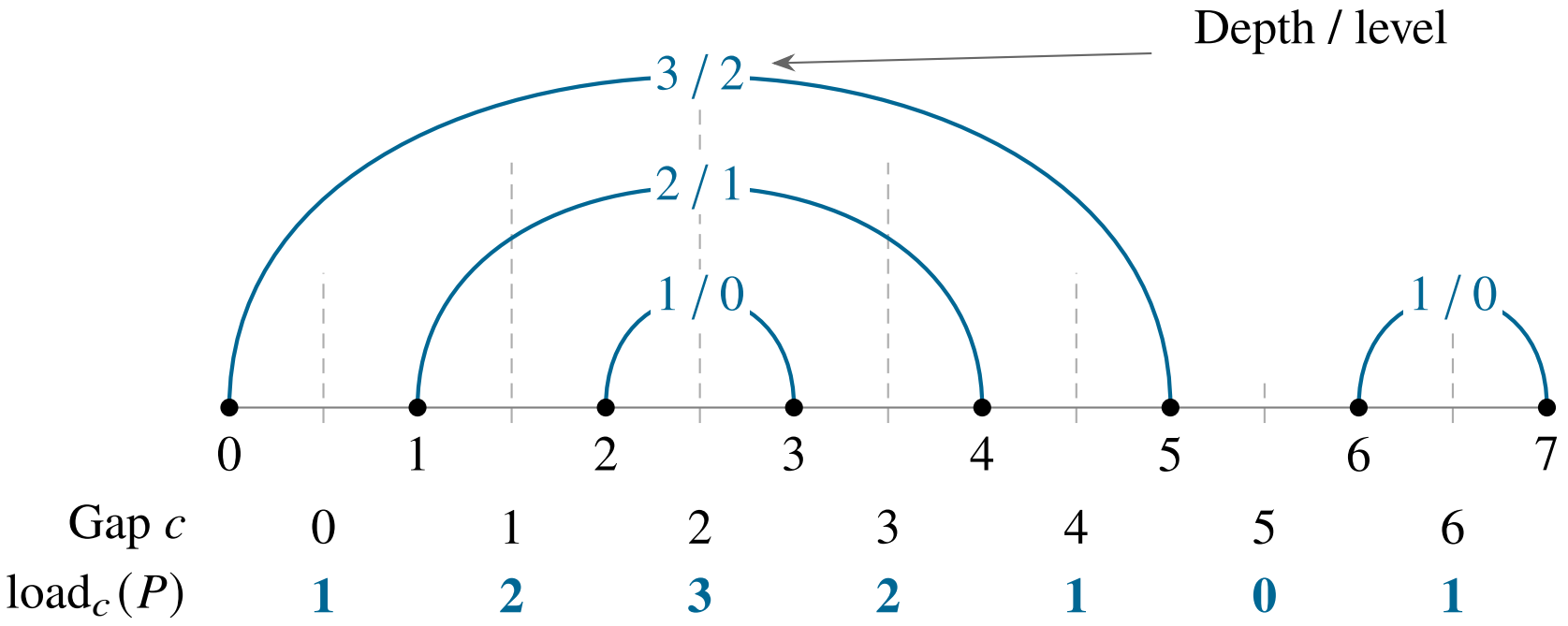

\paragraph{Counting rows from zero.}
On the full grid the row holding the terminals is itself available
for routing. For a perfect matching assign each arc a \emph{routing
level} equal to its depth minus one. Every level-zero arc joins
consecutive terminals. Indeed, if $a<x<b$, perfection gives $x$
a partner. A partner outside $(a,b)$ would cause a crossing, while
a partner inside would force depth at least two. Consequently a
perfect non-crossing matching of load $w+1$ uses levels $0,\ldots,w$
as in Figure~\ref{fig:nesting}. On the fixed-terminal board an idle
terminal may obstruct a direct route. There we use the one-based
depth to send every arc off the row.

\begin{table}[!htb]
\centering\small
\caption{Notation for the construction and the cut bound.}
\label{tab:symbols}
\begin{tabularx}{.97\linewidth}{@{}lX@{}}
\toprule
Symbols & Meaning\\
\midrule
$\vdp,\edp,\ g(a,b)$ & Vertex- and edge-disjoint times on a graph, and vertex-disjoint time on the board\\
$R,C,\ n=RC$ & Grid rows, columns and vertices\\
$a,b,\ k=ab$ & Logical rows, columns and terminals on the board\\
$N=2^T,\ \load_c(P)$ & Points on the line, and arcs over gap $c$ in matching $P$\\
$y_j,\rho_j$ & Gray coordinate and reflection flipping it\\
$h,\lambda=T-h,\ s=2^\lambda$ & High and low coordinate counts, and points per block\\
$Y_i,\tau(u),\theta_i(x)$ & High coordinate $y_{\lambda+i}$, time at tree node $u$, and time for point $x$ to flip $Y_i$\\
$S(T,h),\ \Lambda(T,h)$ & Postorder schedule and its load bound\\
$A,B,\ p$ & Rows and columns of cells, often $A=B=2^p$\\
$H_\pm,W_\pm$ & Smallest ($-$) and largest ($+$) cell heights and widths\\
$D_r,D_c$ & Rounds for collecting up a column and along a row, respectively\\
$\beta,\ y,\ \alpha$ & Cut capacity per round, larger side size and $\log y$\\
$\Gamma(m,D)$ & Alternative collection on $m$ positions ending in round $D$ (Appendix~\ref{sec:board-example})\\
\bottomrule
\end{tabularx}
\end{table}
\FloatBarrier

\section{Previous and related work}\label{sec:related}
\paragraph{Telephone gossip.}
With calls restricted to edges, a complete graph on $n\ge2$ vertices
needs $\ceil{\log n}$ rounds for even $n$ and one more for odd
$n$~\cite{Knodel1975}. For the $M\times M$ grid, Krumme, Cybenko and
Venkataraman~\cite[\S3.2]{Krumme1992} report the result of Farley and
Proskurowski~\cite{FarleyProskurowski1980}. The telephone time is the
diameter $2M-2$ for $M\ge 4$ and five rounds for $M=3$. Since nine is
odd, even the complete graph needs $\ceil{\log 9}+1=5$ rounds.
It can realize any matching of endpoints. Conversely, a telephone
schedule on the grid is legal in both path models. Thus
$5\le\edp(\Grid{3}{3})\le\vdp(\Grid{3}{3})\le5$ in Figure~\ref{fig:gossip}.

\paragraph{Scheduling calls by edge color.}
In the periodic model of Liestman and Richards~\cite{LR93}, a proper
edge coloring specifies which edges may carry calls in each round of
a repeating schedule. Incident edges have different colors,
so each color class is a matching. The $T$-dimensional hypercube
has binary strings of length $T$ as vertices. An edge of coordinate
$t$ joins two strings differing only in bit $t$. Calling along
coordinate $t$ in round $t$ gives each vertex all items obtained
by varying the first $t$ coordinates. Section~\ref{sec:line} gives
another proper $T$-coloring of the same edges. Every vertex still
uses each coordinate once, though different vertices can use them
in different orders.

\paragraph{Gossip in disjoint paths modes.}
Farley's line broadcasting model~\cite{Farley80} allows simultaneous
calls through a common vertex along edge-disjoint paths. Feldmann
et al.~\cite{FHMMP94} studied both edge-disjoint and vertex-disjoint
paths for broadcast, accumulation and gossip.
The report version of the work of Hromkovi\v{c}, Klasing and
St\"ohr~\cite{HKS96} describes a three-phase scheme consisting of
accumulation, gossip among selected vertices and broadcast. We retain
this division. In their grid algorithm Hromkovi\v{c} et al.~\cite[Lemma 3.1 and
Algorithm 3.2]{HKSW95} choose one representative in each column
on a common row. For a power-of-two side, the representatives exchange
information by recursive reflection. First reflect each pair,
then each block of four, and so on up to the entire line. The last
round sends half the representatives across the middle gap.

\paragraph{The edge-disjoint construction.}
Hromkovi\v{c} et al.~\cite[Theorem 3.2.1 and \S4.3]{HKUW97} obtained the square-grid
bound $\tfrac32\log n-\log\log n+O(1)$ for 2EDP. Their Lemma 4.3.1
pipelines several interleaved copies of hypercube gossip with shifted
coordinate orders. This staggers the widest reflections, but paths
from different copies can meet at a grid vertex. Such meetings are
illegal in 2VDP. We stagger the wide reflections within a single
hypercube and arrange that no two arcs in a round cross.

\paragraph{The vertex bisection bound.}
Vertex bisection width measures the minimum number of vertices
needed to separate a graph into two parts of nearly equal size.
For width at most $K_{\rm bis}$, $2\le K_{\rm bis}\le n$,
Klasing~\cite[Theorem 3.1]{Klasing98} proved the lower bound
$2\log n-\log K_{\rm bis}-\log\log K_{\rm bis}-6$.
His Theorem 3.3 concerns the minimum over a class of graphs.

A separate comparison in the outlook of~\cite[\S5, first list,
item~(c), p.~245]{Klasing98} describes a bounded-degree planar graph
$G_3$ with width $O(\sqrt n/\log n)$ and
$\vdp(G_3)\le\vdp(\Grid{M}{M})+O(1)$ for $n=M^2$.
Choose a width upper bound $K_{\rm bis}$ of order $\sqrt n/\log n$.
Then
\[
 \log K_{\rm bis}=\tfrac12\log n-\log\log n+O(1),\qquad
 \log\log K_{\rm bis}=\log\log n+O(1).
\]
The double logarithms cancel, giving $\vdp(G_3)\ge\tfrac32\log n-O(1)$.
Read literally, the comparison would give the same lower bound for
the grid, contradicting Theorem~\ref{thm:square}. The outlook gives
no separate proof of the comparison. Comparing $G_3$ with the grid
\emph{upper bound} of $\tfrac32\log n+O(1)$ available at the time
is consistent with both theorems.

\paragraph{Other communication models and graphs.}
B\"ocken\-hauer~\cite{Bocken99} addressed two questions concerning
one-way listen-in gossip on complete binary trees and an extremal
broadcast example. In the two-way listen-in variant~\cite{Bocken01},
interior vertices learn information as well. One call can then give an item
to many vertices at once, invalidating the doubling argument in
Section~\ref{sec:lower}. Mans and
Shparlinski~\cite{MS14} study bisections and gossip in circulant graphs.
Here the ordering of terminals along a grid line is central to the
construction.

\paragraph{Routing on a grid of patches.}
Beverland, Kliuchnikov and Schoute~\cite[preprint, \S3.2]{BKS22}
connect data sites through auxiliary sites to implement prescribed
quantum operations. In graph terms, the data sites are terminals
and auxiliary sites are available for routing. Each path must leave
one terminal along a vertical edge and reach the other along a
horizontal edge. Our board problem lets the scheduler choose the
pairs and drops this orientation constraint.

\section{Tree-pipelined matchings on a line}\label{sec:line}
Our goal is to keep all $2^T$ points busy for $T$ rounds while
reducing the peak load from $2^{T-1}$ to $O(2^T/T)$. We proceed in
three steps. Gray coordinates turn each hypercube direction into
a non-crossing reflection. A binary tree then assigns different
orders of reflection to different points, while ensuring that the
partners always combine complementary sets of items. Finally,
giving distinct times to the nodes limits how many long arcs can
span any one gap.

\subsection{Reflections}
\paragraph{Eight points.}
In Table~\ref{tab:gray} the positions run from $0$ to $7$. Read the
three partner rows as three possible rounds. The first reverses each
pair, the second each block of four and the third the whole line
(Figure~\ref{fig:arcs}, left). Consider position $2$. Its partners
$3,1,5$ have Gray labels $010,001,111$. Each differs from $011$ in
just one bit, moving from right to left. Thus we can recognize a
hypercube edge by reflecting an interval of the appropriate size.

\begin{table}[!htb]
\centering\small
\caption{Reflections on eight ordered points. The most significant
bit is shown first. Each partner row gives the image of $x$.}
\label{tab:gray}
\begin{tabular}{@{}l*{8}{c}@{}}
\toprule
Position $x$ & 0 & 1 & 2 & 3 & 4 & 5 & 6 & 7\\
\midrule
Binary $b_2 b_1 b_0$ & 000 & 001 & 010 & 011 & 100 & 101 & 110 & 111\\
Gray $y_3 y_2 y_1$ & 000 & 001 & 011 & 010 & 110 & 111 & 101 & 100\\
\midrule
$\rho_1(x)$ & 1 & 0 & 3 & 2 & 5 & 4 & 7 & 6\\
$\rho_2(x)$ & 3 & 2 & 1 & 0 & 7 & 6 & 5 & 4\\
$\rho_3(x)$ & 7 & 6 & 5 & 4 & 3 & 2 & 1 & 0\\
\bottomrule
\end{tabular}
\end{table}

\paragraph{General rule.}
Write $N=2^T$ and denote by $b_i(x)$ the bit of weight $2^i$ in $x$,
where $0\le x<N$ and $b_T(x)=0$. For $1\le j\le T$ put
\[
 y_j(x)=b_{j-1}(x)\xor b_j(x),\qquad
 \rho_j(x)=x\xor(2^j-1),
\]
where $\xor$ denotes bitwise exclusive or. These $y_j$ are the
binary-reflected Gray code, with $y_1$ least significant and
$y_T=b_{T-1}$ most significant. An aligned interval of
order $j$ consists of the $2^j$ consecutive integers starting at a
multiple of $2^j$.

\begin{fact}\label{fact:gray}
The map $x\mapsto (y_1(x),\ldots,y_T(x))$ is a bijection onto
$\bits^T$. The map $\rho_j$ reflects each aligned interval of order $j$
and changes precisely the coordinate $y_j$.
\end{fact}
\begin{proof}
Starting at $b_T=0$, recover the bits by $b_{i-1}=y_i\xor b_i$.
The mask $2^j-1$ has ones precisely in its lowest $j$ bits.
For $x=q2^j+z$ with $0\le z<2^j$, the mask complements those bits
of $z$ and leaves the higher bits unchanged. The image is
$q2^j+(2^j-1-z)$. Both bits defining $y_i$ flip if $i<j$, exactly one
flips if $i=j$, and neither flips if $i>j$.
\end{proof}

\subsection{A timetable on a binary tree}
Give the widest reflection the most time slots. A binary tree
will divide its calls among the leaves and arrange for partners
to have used the same set of coordinates by the time they meet.

Choose $0\le h\le T$, put $\lambda=T-h$ and $s=2^\lambda$,
and divide the ordered points into consecutive blocks of $s$ points.
For a point $x$ in block $d=\floor{x/2^\lambda}$, write
$x=d2^\lambda+z$ with $0\le z<s$. The bits from $b_\lambda(x)$
upwards depend only on $d$. Hence the \emph{high coordinates}
\[
 Y_k(x)=y_{\lambda+k}(x)=b_{\lambda+k-1}(x)\xor b_{\lambda+k}(x),
 \qquad 1\le k\le h,
\]
are constant on each block. Reflections in the remaining \emph{low}
coordinates $y_1,\ldots,y_\lambda$ stay within a block.

\paragraph{Which block calls when?}
The nodes of our tree are the binary strings of length less than $h$.
Give each node $u$ a time $\tau(u)\in\{1,\ldots,T\}$, subject to the
condition that both children, when present, have earlier times than
their parent. The high rounds for $x$ occur at
\[
 \theta_k(x)=\tau\big(Y_1(x),\ldots,Y_{k-1}(x)\big),\quad
 1\le k\le h .
\]
For $h\ge1$ the indices count down in time. The first high round
on each branch is at a leaf ($Y_h=y_T$, the widest reflection)
and the last is at the root $\varepsilon$ ($Y_1$, the narrowest).
Thus $\theta_h(x)<\cdots<\theta_1(x)$. At $\theta_k(x)$ point $x$ calls
$\rho_{\lambda+k}(x)$. In the other $\lambda$ rounds, in increasing
time order, it calls $\rho_1(x),\ldots,\rho_\lambda(x)$.
The $j$th low reflection can therefore take place in different
rounds in different blocks. For $h=0$ the tree is empty and all
rounds are local.

\paragraph{Why this tree?}
Partners flipping $Y_k$ agree on the prefix $Y_1,\ldots,Y_{k-1}$
that sets their meeting time. By then both have already used all
deeper coordinates. For load, the reflection $\rho_{\lambda+k}$
would put $2^{\lambda+k-1}$ calls over the center of each interval
of order $\lambda+k$. The $2^{k-1}$ nodes at depth $k-1$ divide
those calls into equal groups, each of size
\[
 2^{\lambda+k-1}/2^{k-1}=2^\lambda=s .
\]
This is the same group size at every depth. We prove the equal
division in Theorem~\ref{thm:tree}.

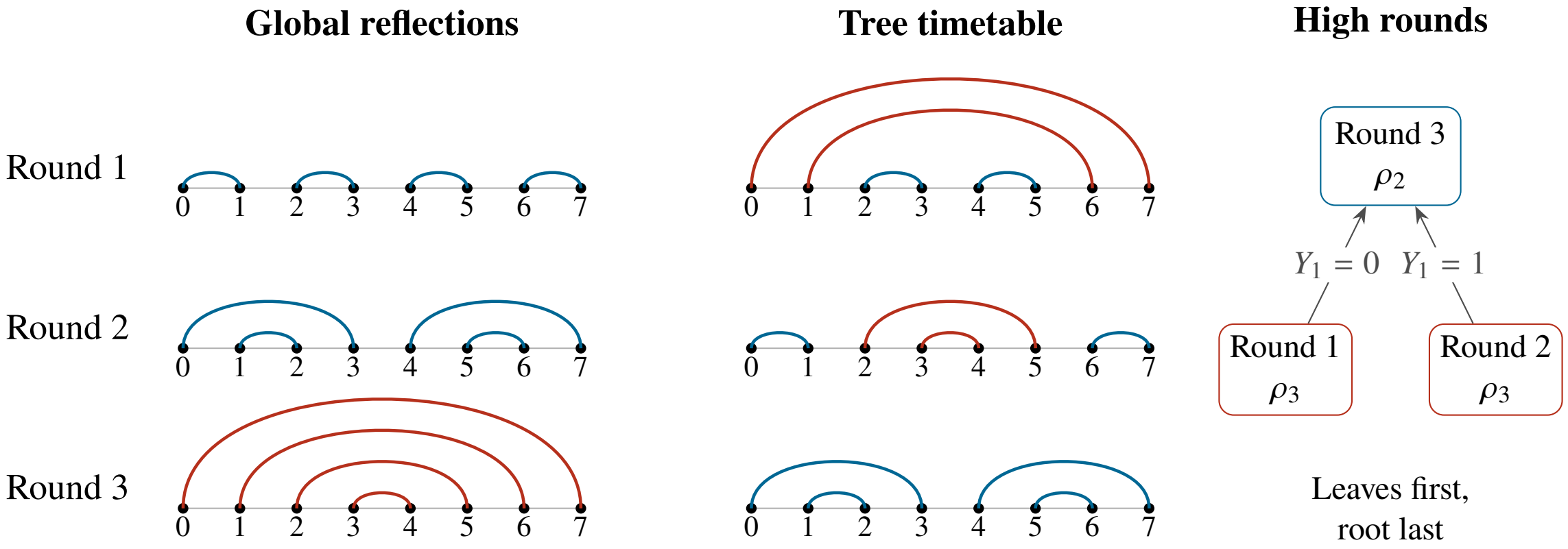
\begin{figure}[!htb]
\centering
\begin{tikzpicture}[x=.548cm,y=.515cm,font=\small]
\foreach \x/\titletext in {0/Global reflections,10/Tree timetable}{
 \node[font=\small\bfseries] at (\x+3.5,3.1) {\titletext};
}
\foreach \i in {0,1,2}{
 \node[anchor=east] at (-.7,-3*\i+.4) {Round \the\numexpr\i+1\relax};
 \foreach \x in {0,10}{
  \begin{scope}[shift={(\x,-3*\i)}]
   \draw[black!30] (0,0)--(7,0);
   \foreach \p in {0,...,7}{
    \fill (\p,0) circle (1.45pt);
    \node[below,font=\scriptsize,inner sep=2pt] at (\p,0) {\p};
   }
  \end{scope}
 }
}
\foreach \x/\i/\pairs in {
0/0/{0/1,2/3,4/5,6/7},
0/1/{0/3,1/2,4/7,5/6},
0/2/{0/7,1/6,2/5,3/4},
10/0/{0/7,1/6,2/3,4/5},
10/1/{0/1,2/5,3/4,6/7},
10/2/{0/3,1/2,4/7,5/6}}{
 \begin{scope}[shift={(\x,-3*\i)}]
 \foreach \a/\b in \pairs {
  \ifnum\a<4 \ifnum\b>3 \def\arcink{BrickRed}\else\def\arcink{MidnightBlue}\fi
  \else\def\arcink{MidnightBlue}\fi
  \draw[\arcink,line width=.85pt] (\a,0) .. controls
   (\a,{.39*(\b-\a)}) and (\b,{.39*(\b-\a)}) .. (\b,0);
 }
 \end{scope}
}
\begin{scope}[shift={(21.25,-1.4)},font=\footnotesize]
 \node[font=\small\bfseries] at (0,4.5) {High rounds};
 \node[draw=MidnightBlue,rounded corners,align=center,inner sep=4pt] (root) at (0,2)
 {Round 3\\$\rho_2$};
 \foreach \x/\name/\round/\bit in {-1.85/l/1/0,1.85/r/2/1}{
  \node[draw=BrickRed,rounded corners,inner sep=3pt,align=center] (\name) at (\x,-2)
    {Round \round\\$\rho_3$};
  \draw[black!70,-Stealth] (\name) -- (root) node[midway,fill=white,inner sep=1pt] {$Y_1=\bit$};
 }
 \node[align=center] at (0,-4.6) {Leaves first,\\root last};
\end{scope}
\end{tikzpicture}
\caption{The same hypercube edges on eight terminals in two orders. Red arcs
cross the middle gap. The tree distributes these arcs over two rounds.
The global loads are $1,2,4$ and the scheduled loads are $3,2,2$.
Arrows on the tree point from earlier calls to later ones.}
\label{fig:arcs}
\end{figure}
\paragraph{Tracing the right side of Figure~\ref{fig:arcs}.}
For $T=3$, $h=2$ we have $s=2$ and the four blocks have
$Y_1=y_2$ values $0,1,1,0$. Give the two leaves times $1,2$
and the root time $3$. The outer blocks use $\rho_3$ first,
pairing $0,1$ with $7,6$, while the middle blocks use $\rho_1$.
In round two the roles reverse. Each outer point now knows
$\{0,1,6,7\}$, each middle point $\{2,3,4,5\}$. The root uses
$\rho_2$ to pair each outer point with a middle point, so every
point receives the missing four items. The middle gap carries
only two calls at a time. Gap $2$ carries three in round one,
because the local arc $(2,3)$ lies under both long arcs.

\subsection{Why every point learns every item}
\begin{lemma}\label{lem:perfect}
The partner rule defines a perfect matching in every round.
\end{lemma}
\begin{proof}
In a high round $t=\theta_k(x)$ the partner $x'$ differs from $x$
only in $Y_k$ in Gray coordinates. It has the same times $\theta_i$
for $i\le k$, in particular the same time for coordinate $Y_k$.
In a low round the partner lies in the same block and hence has all
the same high times. The remaining rounds have the same order for
both points, so $t$ has the same rank $j$ in both low lists. They
therefore use the same $\rho_j$.
Applying the same reflection twice returns to $x$, and changing
one Gray bit cannot fix $x$. Thus every point is in exactly one pair.
Over the $T$ rounds it uses each coordinate once, so the rounds
also give a proper edge coloring of the hypercube.
\end{proof}

Think of the items known at $x$ as a subcube. Coordinates already
used are free to vary. The rest are fixed at their values at $x$.
High coordinates run in descending order, so those still waiting
after round $t$ form a prefix $Y_1,\ldots,Y_\kappa$.
The $h-\kappa$ high rounds already completed leave
$L=t-(h-\kappa)$ low rounds completed, using $y_1,\ldots,y_L$.
Thus the two lines of~\eqref{eq:cube} specify exactly the coordinates
still fixed.

\begin{lemma}[Asynchronous hypercube]\label{lem:cube}
For $0\le t\le T$, put
\[
 \kappa=\kappa_t(x)=\#\{k:\theta_k(x)>t\},\qquad
 L=L_t(x)=t-(h-\kappa).
\]
After round $t$ the items known to $x$ are exactly those of points $z$
satisfying both sets of equalities
\begin{equation}\label{eq:cube}
 \begin{aligned}
  Y_i(z)&=Y_i(x) &&(1\le i\le\kappa),\\
  y_j(z)&=y_j(x) &&(L<j\le\lambda).
 \end{aligned}
\end{equation}
Consequently gossip is complete after round $T$.
\end{lemma}
\begin{proof}
At $t=0$ we have $\kappa=h$ and $L=0$, so all coordinates in~\eqref{eq:cube} are fixed. By Fact~\ref{fact:gray}
the resulting set is $\{x\}$.

Assume the assertion at $t-1$ and let $x'$ be the partner of $x$.
In a high round $t=\theta_k(x)$ the high coordinates still to be used
just before the exchange are $Y_1,\ldots,Y_k$ for both partners.
Indeed, their times for $i\le k$ agree, and the times for $i>k$ lie
strictly before $t$ on both branches. The partners may have interleaved high and low rounds differently.
Yet each has used exactly $h-k$ high coordinates. Each has therefore
used exactly $t-1-(h-k)$ low coordinates, the same initial segment
of the low list. This count is unchanged by the high exchange.
The two sets in the induction hypothesis have opposite values of
$Y_k$ and identical constraints on every other coordinate. Their
union drops the constraint on $Y_k$, as required.

If this is the $j$th low round, both partners have the same high
times and have completed $j-1$ low rounds. Thus
$L_{t-1}=j-1$ becomes $L_t=j$ while $\kappa$ stays fixed. The constraints differ
only on $y_j$, and taking the union removes precisely that constraint.
This proves the induction. By Fact~\ref{fact:gray} the free coordinates
give $2^{h-\kappa+L}=2^t$ items, hence all $2^T$ at $t=T$.
\end{proof}

\subsection{An injective timetable and the load bound}
\begin{figure}[!htb]
\centering
\begin{tikzpicture}[x=1cm,y=1.22cm,font=\small,
 event/.style={draw=MidnightBlue,rounded corners=3pt,inner sep=3.5pt,fill=MidnightBlue!5},
 preceding/.style={-Stealth,black!65,thick}]
\foreach \x/\y/\id/\prefix/\t in {
  0/0/a/00/1,2.35/0/b/01/2,1.175/1/c/0/3,
  4.7/0/d/10/4,7.05/0/e/11/5,5.875/1/f/1/6,
  3.525/2/g/\varepsilon/7}{
  \node[event] (\id) at (\x,\y) {$\prefix$\enspace\textcolor{BrickRed}{\bfseries \t}};
}
\foreach \a/\b in {a/c,b/c,d/f,e/f,c/g,f/g}
  \draw[preceding] (\a)--(\b);
\foreach \y/\depth/\count/\high/\rhoindex in {2/0/1/1/5,1/1/2/2/6,0/2/4/3/7}{
  \node[left] at (-1,\y) {Depth $\depth$};
  \node[right] at (8.1,\y) {$\count$ \ifnum\count=1 node\else nodes\fi};
  \node[right] at (9.85,\y) {$Y_{\high}$ via $\rho_{\rhoindex}$};
}
\end{tikzpicture}
\caption{Postorder for $T=7$, $h=3$. Each box gives a prefix $u$
and its \textbf{round} $\tau(u)$. Follow the arrows from children
to parents. A point with prefix $10$ uses high reflections in
rounds $4,6,7$ and low reflections in the other four rounds.}
\label{fig:postorder}
\end{figure}
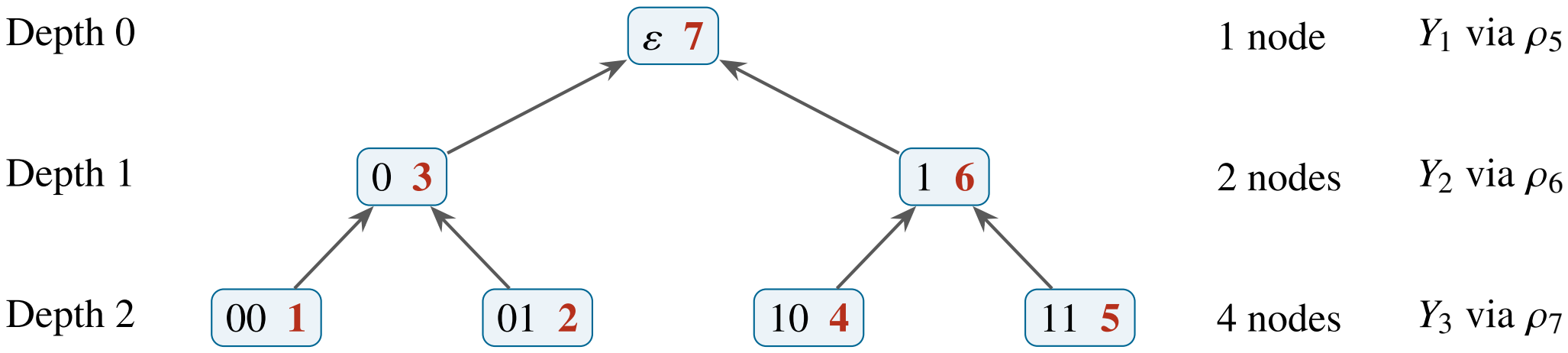

If $2^h-1\le T$, we can give all the nodes distinct times. For example,
visit the left subtree, the right subtree and then the parent, recursively.
If $\operatorname{po}(u)$ is the index of $u$ in this postorder,
beginning at one, put
\[
 \tau(u)=T-(2^h-1)+\operatorname{po}(u).
\]
Write $S(T,h)$ for this schedule. Both children precede their parent.
The shift reserves the last $2^h-1$ slots for the nodes, leaving the
first $T-(2^h-1)$ rounds entirely local. For $T=4$, $h=2$ the times
of $0,1,\varepsilon$ are $2,3,4$. Figure~\ref{fig:postorder} shows
how the next tree size introduces an intermediate depth.

\begin{theorem}[Load of the tree schedule]\label{thm:tree}
Let $T\ge1$, $0\le h\le T$ and $s=2^{T-h}$. For any injective
timetable with children earlier than parents, every matching is
non-crossing and its load is at most
\[
 \Lambda(T,h)=
 \begin{cases}
 s/2 & h=0,\\
 s+\floor{s/2} & h\ge1 .
 \end{cases}
\]
\end{theorem}
\begin{proof}
At most one node has the current time. Suppose first there is such
a node $u=(u_1,\ldots,u_{k-1})$. A block is \emph{active} exactly
when $(Y_1,\ldots,Y_{k-1})=u$. Its points use $\rho_{\lambda+k}$.
Every other block uses a low reflection.

\emph{Two active blocks per interval.}
Partition the line into aligned intervals $J$ of order $\lambda+k$.
Each contains $2^k$ blocks. In one such $J$ the block indices are
$d=q2^k+v$, $0\le v<2^k$, with $q$ fixed. Dividing $x$ by
$2^\lambda$ and taking the floor shifts bit $\lambda+i$ of $x$
to bit $i$ of $d$. The lowest $k$ bits of $d$ are exactly those of
$v$. Thus for $1\le i<k$,
\[
 Y_i=b_{i-1}(d)\xor b_i(d)=b_{i-1}(v)\xor b_i(v).
\]
Choose $b_{k-1}(v)$ freely. Working downwards,
$b_{i-1}(v)=u_i\xor b_i(v)$ determines every other bit.
Reversing the initial choice complements all $k$ bits. Hence the two
active blocks are at positions $v$ and $2^k-1-v$. For example,
$k=3$ and $u=(0,1)$ give $(011)_2=3$ and $(100)_2=4$.
Reflection in $J$ pairs the blocks in reverse order. For points
$x_1<x_2$ in the left active block we have
$x_1<x_2<\rho_{\lambda+k}(x_2)<\rho_{\lambda+k}(x_1)$.
All $s$ high arcs in $J$ are therefore nested.

\emph{Local calls.}
Points in an inactive block have identical high times and hence use
the same low reflection $\rho_j$, $j\le\lambda$. The aligned
intervals of order $j$ partition the block since $2^j$ divides $s$.
Each such interval contains $2^{j-1}$ nested arcs.

\emph{Why no arcs cross.}
Two high arcs are nested in the same $J$ or disjoint in different
intervals $J$. Two low arcs are disjoint in different blocks or
different order-$j$ intervals, and nested within one such interval.
Finally, both endpoints of a high arc are in active blocks. An
inactive block is a consecutive interval containing neither endpoint.
It must lie wholly inside or wholly outside the high arc. The same
holds for any low arc in that block.

\emph{Counting over one gap.}
Only the interval $J$ containing both sides of the gap can contribute
high arcs, at most $s$. A gap between blocks carries no low arcs.
Within an inactive block, at most one order-$j$ interval spans the
gap, adding at most
$2^{j-1}\le2^{\lambda-1}=s/2$ arcs when $\lambda\ge1$.
This extra load occurs under long arcs in Figure~\ref{fig:arcs}.
When $s=1$ there are no low rounds. If no node has the current
time, only the local count applies, covering $h=0$ as well.
\end{proof}

\begin{proof}[Proof of Theorem~\ref{thm:line}]
Take $h=\floor{\log(T+1)}$. Then $2^h-1\le T$ and
$2^h>(T+1)/2$. Lemmas~\ref{lem:perfect} and~\ref{lem:cube} give
perfect matchings and completion. Theorem~\ref{thm:tree} gives
non-crossing and
$\Lambda(T,h)\le\tfrac32s=\tfrac32\,2^T/2^h<3\cdot 2^T/(T+1)$.
\end{proof}

\paragraph{What injectivity buys.}
For $S(4,2)$ the loads are $1,6,4,4$. Round one uses $\rho_1$.
In round two the four long arcs enclose a local reflection $\rho_2$
contributing two more arcs. In round three the four long arcs
join the two middle blocks and the local arcs are outside them.
The root reflects blocks of eight in round four.
The branch order alone suffices for Lemma~\ref{lem:cube}, but
giving both leaves the same time would put all eight long arcs over
the middle gap together.
\FloatBarrier

\section{Gossip on grids}\label{sec:grid}
We first realize a non-crossing matching by paths in a strip.
We then choose the sizes of the strips in both directions. Finally,
we modify the paths and the collection step when no terminal may
be an interior vertex of a path.

\subsection{Routing in a strip}
\begin{lemma}\label{lem:strip}
Place the terminals of a perfect non-crossing matching at
$(r,x_0),\ldots,(r,x_{B-1})$ with $x_0<\cdots<x_{B-1}$.
Suppose the grid contains rows $r$ through $r+w$.
If the load is at most $w+1$, the matching can be realized by
vertex-disjoint paths in rows $r,\ldots,r+w$.
\end{lemma}
\begin{proof}
Route $(a,b)$ of routing level $\ell$ down column $x_a$ to row $r+\ell$,
along that row to column $x_b$, and up to the terminal. At level
zero the terminals are consecutive in the matching's ordered set.
There may be grid vertices between them. None is an endpoint in this
round, and the full grid allows them as interior vertices.
Disjoint arcs use disjoint column intervals. For a nested arc
$(c,d)$ with $a<c<d<b$, its path stays in columns $[x_c,x_d]$
and rows $[r,r+\ell']$ for a level $\ell'<\ell$. The outer
vertical legs at $x_a,x_b$ lie outside those columns. Within them
the outer path uses only row $r+\ell$, below the inner path.
\end{proof}

\subsection{A rectangular array of representatives}\label{sec:array}
\paragraph{Collection along a path.}
On $v_0,\ldots,v_{m-1}$ first pair adjacent positions starting
at zero, then double the stride in each successive round. For
$m=5$ the calls are
\[
 \underbrace{(0,1),\ (2,3)}_{\text{round 1}}\qquad
 \underbrace{(0,2)}_{\text{round 2}}\qquad
 \underbrace{(0,4)}_{\text{round 3}} .
\]
The last position waits until the last round. In general, the
leftmost position of each block collects its items as follows.
In round $u=1,\ldots,\ceil{\log m}$, for each multiple $x$ of $2^u$
with $x+2^{u-1}<m$, join $v_x$ to $v_{x+2^{u-1}}$ along the path.
The segments lie in disjoint index intervals $[x,x+2^u)$. Inductively,
after round $u$ the first vertex in each of these intervals holds
all its items, including for the last interval truncated at $m$.
The induction simply joins the two halves when the second half is
nonempty. Thus $v_0$ collects everything. Short paths can be padded
with idle rounds.

\begin{theorem}[Array construction]\label{thm:array}
Fix $1\le A\le R$ and $1\le B\le C$. Write
\[
 H_-=\floor{R/A},\quad H_+=\ceil{R/A},\qquad
 W_-=\floor{C/B},\quad W_+=\ceil{C/B}.
\]
Suppose that gossip on $B$ ordered terminals is completed by $T_B$
perfect non-crossing matchings of load at most $H_-$, and similarly
on $A$ terminals by $T_A$ matchings of load at most $W_-$.
We allow an empty schedule on one terminal. Then
\begin{equation}\label{eq:array}
 \vdp(\Grid{R}{C})\le T_A+T_B+
 2\ceil{\log H_+}+2\ceil{\log W_+}.
\end{equation}
\end{theorem}
\begin{proof}
Number rows and columns starting at zero. Put $r_i=\floor{iR/A}$
for $0\le i\le A$ and $c_j=\floor{jC/B}$ for $0\le j\le B$.
The cell $[r_i,r_{i+1})\times[c_j,c_{j+1})$ has representative
$(r_i,c_j)$. Writing $R=qA+t$, $0\le t<A$, gives
\[
 r_{i+1}-r_i=q+\floor{(i+1)t/A}-\floor{it/A}\in\{H_-,H_+\}
\]
since the floor increases by at most one, and never increases when
$t=0$. Likewise each width is $W_-$ or $W_+$. The largest dimensions
bound the time needed for collection. The smallest dimensions give
the space available for routing in every strip.

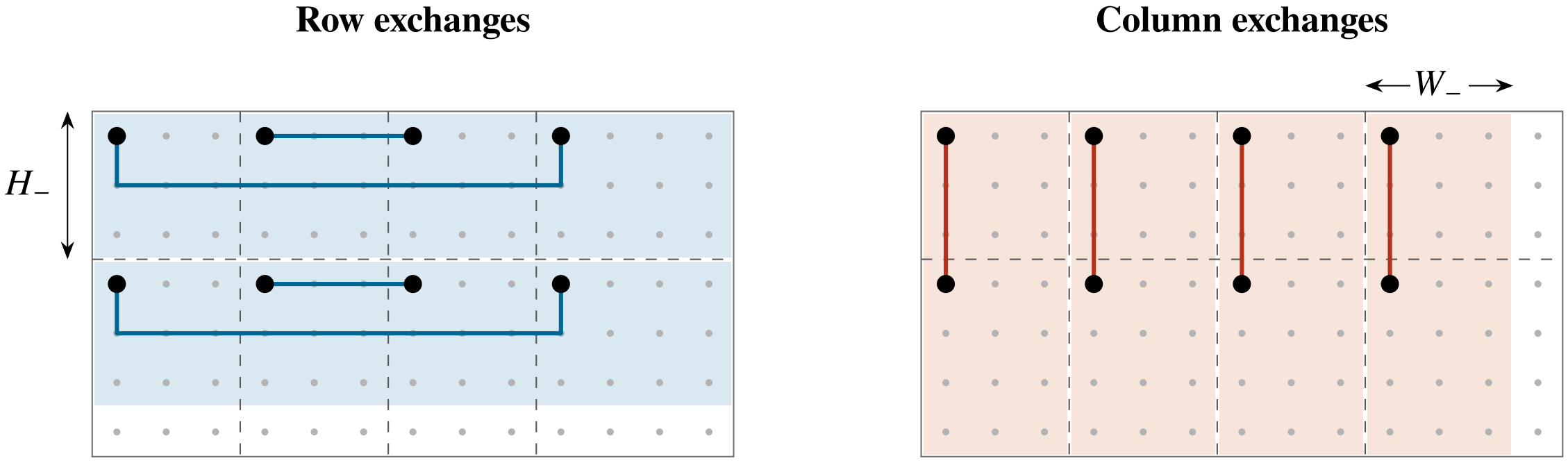
\begin{figure}[!htb]
\centering
\begin{tikzpicture}[x=.47cm,y=.47cm,font=\small,
  route/.style={MidnightBlue,line width=1.15pt,line join=round},
  border/.style={black!65,dashed,thin}]
\foreach \off/\panel in {0/0,16.8/1}{
 \begin{scope}[shift={(\off,0)}]
 \ifnum\panel=0
   \node[font=\small\bfseries] at (6,2.3) {Row exchanges};
   \foreach \r in {0,3}
     \fill[MidnightBlue!10] (-.45,-\r+.45) rectangle (12.45,-\r-2.45);
   \draw[<->,>=Stealth] (-1,.5)--(-1,-2.5)
     node[left,midway] {$H_-$};
 \else
   \node[font=\small\bfseries] at (6,2.3) {Column exchanges};
   \foreach \c in {0,3,6,9}
     \fill[BrickRed!10] (\c-.45,.45) rectangle (\c+2.45,-6.45);
   \draw[<->,>=Stealth] (8.5,1.02)--(11.5,1.02)
     node[midway,fill=white,inner sep=1pt] {$W_-$};
 \fi
 \draw[black!55] (-.5,.5) rectangle (12.5,-6.5);
 \foreach \c in {2.5,5.5,8.5} \draw[border] (\c,.5)--(\c,-6.5);
 \draw[border] (-.5,-2.5)--(12.5,-2.5);
 \foreach \r in {0,...,6} \foreach \c in {0,...,12}
   \fill[black!30] (\c,-\r) circle(.95pt);
 \ifnum\panel=0
   \foreach \r in {0,3}
     \draw[route] (0,-\r)--(0,-\r-1)--(9,-\r-1)--(9,-\r)
          (3,-\r)--(6,-\r);
 \else
   \foreach \c in {0,3,6,9} \draw[route,BrickRed] (\c,0)--(\c,-3);
 \fi
 \foreach \r in {0,3} \foreach \c in {0,3,6,9}
   \fill (\c,-\r) circle(2.45pt);
 \end{scope}
}
\end{tikzpicture}
\caption{A $7\times13$ grid with two rows and four columns of cells.
Black dots are the representatives $(r_i,c_j)$, and dashed lines
separate cells. Shading marks the first three rows or columns of
each strip. The paths show one round in each direction. The last
grid row and column are needed for collection but can be left out
of their respective routing strips.}
\label{fig:array}
\end{figure}

\emph{Collection.}
In every cell collect along each row to its first vertex. Then collect
along the first column to the representative. Distinct cells are
disjoint. This takes at most $\ceil{\log W_+}+\ceil{\log H_+}$ rounds.

\emph{Gossip.}
For every $i$ perform the $B$-terminal schedule among the representatives
in row $r_i$. Each representative starts with its entire cell's items,
which act as one item by Fact~\ref{fact:time}. By Lemma~\ref{lem:strip}
the paths fit in rows $r_i,\ldots,r_i+H_--1$. These rows lie strictly
above $r_{i+1}$ and are disjoint for different $i$ (Figure~\ref{fig:array}).
Each representative now knows all the items in its row of cells.
Next perform the transposed $A$-terminal schedule in each column
$c_j$, using the first $W_-$ columns of its strip. Each representative
now knows every item.

\emph{Dissemination.}
Reverse the collection rounds. Fact~\ref{fact:time} shows that every
vertex learns the items of its representative. Summing the costs
gives~\eqref{eq:array}.
\end{proof}

\begin{figure}[!ht]
\centering
\begin{tikzpicture}[x=.47cm,y=.47cm,step=1,font=\small,
  route/.style={MidnightBlue,line width=1.1pt,line join=round},
  longroute/.style={BrickRed,line width=1.1pt,line join=round}]
\foreach \i/\desc in {0/{1, 7},1/{2, 6},2/{3},3/{4},4/{5}}{
  \pgfmathsetmacro{\xoff}{\i<2 ? 5+10*\i : 10*(\i-2)}
  \pgfmathsetmacro{\yoff}{\i<2 ? 0 : -4.6}
  \begin{scope}[shift={(\xoff,\yoff)}]
    \node[above] at (3.5,.3) {\desc};
    \draw[black!18] (0,0) grid (7,-2);
    \foreach \x in {0,...,7}{
      \foreach \y in {0,-1,-2}{\fill[black!35] (\x,\y) circle(1.1pt);}
    }
    \ifnum\i<2
      \foreach \x in {0,...,7}{
        \draw[route] (\x,0)--(\x,{-1-\i});
        \fill[MidnightBlue] (\x,{-1-\i}) circle(2.45pt);
      }
    \fi
    \ifnum\i=2
      \draw[longroute] (0,0)--(0,-2)--(7,-2)--(7,0);
      \draw[longroute] (1,0)--(1,-1)--(6,-1)--(6,0);
      \draw[route] (2,0)--(3,0) (4,0)--(5,0);
    \fi
    \ifnum\i=3
      \draw[longroute] (2,0)--(2,-1)--(5,-1)--(5,0) (3,0)--(4,0);
      \draw[route] (0,0)--(1,0) (6,0)--(7,0);
    \fi
    \ifnum\i=4
      \foreach \x in {0,4}{
        \draw[route] (\x,0)--(\x,-1)--(\x+3,-1)--(\x+3,0)
          (\x+1,0)--(\x+2,0);
      }
    \fi
    \foreach \x in {0,...,7}{\fill[MidnightBlue] (\x,0) circle(2.45pt);}
  \end{scope}
}
\end{tikzpicture}
\caption{A seven-round schedule on the $3\times8$ grid. Labels give
round numbers. For instance, the first panel gives round $1$ of
collection and round $7$ of dissemination in reverse order. In
rounds $3$--$5$ the top row performs $S(3,2)$ using the other rows
for routing. Dark dots mark endpoints and the highlighted paths
realize the arcs over the middle gap.}
\label{fig:strip}
\end{figure}
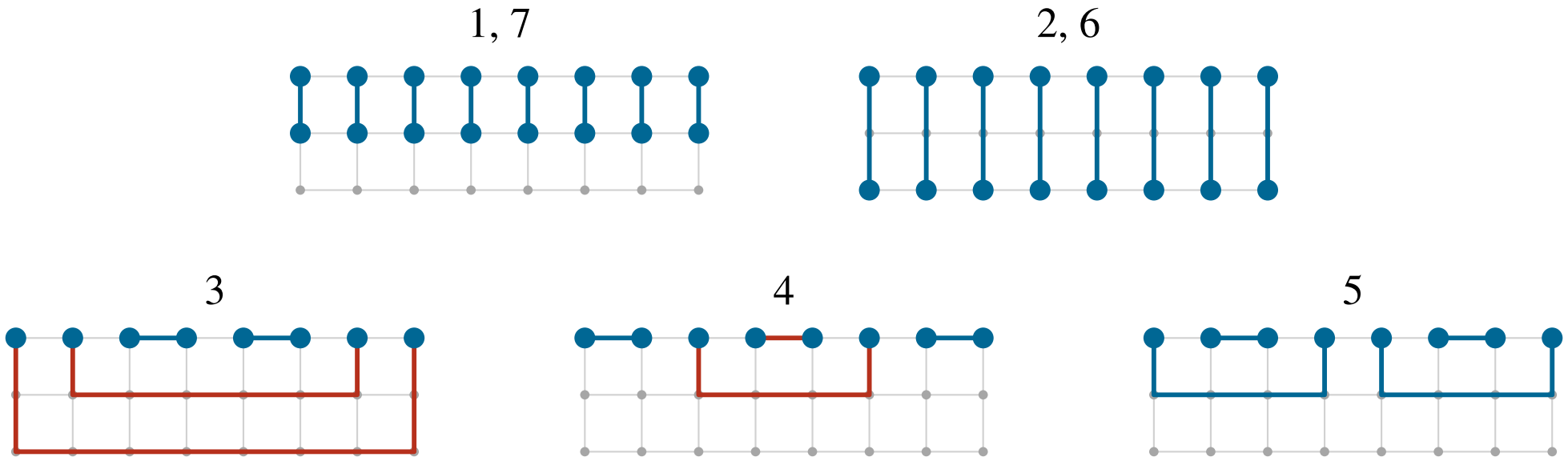

For example, on a $3\times8$ grid choose $A=1$, $B=8$ and the
schedule $S(3,2)$. Its load is three. Collection and dissemination
each take two rounds and gossip among the representatives takes three.
Figure~\ref{fig:strip} gives the resulting seven rounds.

\FloatBarrier

\subsection{Choice of the array size}
For $16\le R\le C$, let $n=RC$ and try $A=B=2^p$ with $p\ge2$.
Use $S(p,h)$ with $h=\floor{\log(p+1)}$ so the tree fits in $p$ rounds. Its block size $s=2^{p-h}$ is even and at
least two. Indeed $p-h\ge1$ at $p=2$, and for $p\ge3$ we have
$p+1\le2^{p-1}$ by induction. Theorem~\ref{thm:tree} therefore gives
$\Lambda(p,h)=3s/2$.

\emph{How much space to reserve.}
Round $3s/2$ up to $2s$, leaving $s/2\ge1$ extra row for the board
construction below. The shorter dimension sets the constraint
\[
 R/2^p\ge2s=2^{p-h+1}
 \quad\Longleftrightarrow\quad R\ge2^{2p-h+1}.
\]
Thus define $E(p)=2p-\floor{\log(p+1)}+1$ and choose the largest
$p\ge2$ with $2^{E(p)}\le R$. Such a choice exists because
$E(2)=4$, $R\ge16$, and
\[
 E(p+1)-E(p)=2-\big(\floor{\log(p+2)}-\floor{\log(p+1)}\big)
 \in\{1,2\}.
\]
Since $2s$ is an integer, the choice guarantees
\begin{equation}\label{eq:fit}
 \floor{C/2^p}\ge\floor{R/2^p}\ge2^{p-h+1}
 =4\cdot2^{p-h-1}\ge\Lambda(p,h)+1 .
\end{equation}

\emph{How many representatives this permits.}
Write $B=2^p$. By maximality, $B$ meets our strip requirement
and $2B$ fails it. Since $\floor{\log(p+2)}\ge\max(h,2)$,
\[
 2p-h+1\le\log R<E(p+1)=2p+3-\floor{\log(p+2)}
 \le\min(2p+3-h,2p+1).
\]
Using the upper bound $2p+3-h$ and isolating $2p$ gives
\[
 \log R+h-3<2p\le\log R+h-1
 \quad\Longrightarrow\quad
 \frac{R\,2^h}{8}<B^2\le\frac{R\,2^h}{2}.
\]
By definition, $2^h\le p+1<2^{h+1}$. Combining this with the
other bound $\log R<2p+1$ and with $h\le p$ gives
\[
 \tfrac14\log R<\tfrac12(p+1)<2^h\le p+1\le 2p-h+1\le\log R .
\]
Thus $R\log R/32<B^2\le R\log R/2$, as suggested by the strip
calculation in the introduction. Taking logs of the lower bound yields
\begin{equation}\label{eq:p}
 2p=2\log B>\log R+\log\log R-5.
\end{equation}

\begin{theorem}[Rectangles]\label{thm:rect}
For $16\le R\le C$ and $n=RC$,
\[
 \vdp(\Grid{R}{C})<2\log n-\log R-\log\log R+9 .
\]
\end{theorem}
\begin{proof}
By~\eqref{eq:fit}, $A=B=2^p$ permits $S(p,h)$ in both directions.
For $z\ge1$, $\ceil{\log\ceil{z}}=\ceil{\log z}$ since
$\ceil{z}\le2^j$ exactly when $z\le2^j$ for integers $j\ge0$.
Using~\eqref{eq:array}, $\ceil{x}<x+1$ and~\eqref{eq:p} in turn gives
\begin{align*}
 \vdp(\Grid{R}{C})
 &\le2p+2\ceil{\log(R/2^p)}+2\ceil{\log(C/2^p)}\\
 &<2p+2(\log R-p+1)+2(\log C-p+1)\\
 &=2\log n-2p+4\\
 &<2\log n-\log R-\log\log R+9 .\qedhere
\end{align*}
\end{proof}

\begin{proof}[Proof of Theorem~\ref{thm:square}]
With $R=C=M$ and $n=M^2$ the upper bound becomes
\[
 2\log n-\tfrac12\log n-(\log\log n-1)+9
 =\tfrac32\log n-\log\log n+10 .\qedhere
\]
\end{proof}

\paragraph{An example with unequal cell sizes.}
For $R=35$ and $C=67$, we have $2^{E(3)}=32\le35<128=2^{E(4)}$,
so $p=3$, $h=2$ and $A=B=8$. The heights are four or five and
the widths eight or nine. The load bound is $3$, which fits even
in the shortest strip. The largest cells set the time in~\eqref{eq:array},
\[
 2\cdot3+2\ceil{\log5}+2\ceil{\log9}=6+6+8=20
 \quad\text{rounds}.
\]

\subsection{Fixed terminals at quarter density}\label{sec:board}
The board $\Board{a}{b}=\Grid{2a-1}{2b-1}$ has an $a\times b$
array of terminals. Logical position $(i,j)$ is at board position
$(2i,2j)$, with $0\le i<a$ and $0\le j<b$. Between consecutive
terminal rows or columns is one free routing row or column.
The terminal density $ab/((2a-1)(2b-1))$ tends to $1/4$ as both
sides grow. Every path must have terminal endpoints and only
nonterminals in its interior. We seek the minimum vertex-disjoint
time $g(a,b)$.

Use the cells of Theorem~\ref{thm:array} in logical coordinates
with $R=a$ and $C=b$. A long horizontal call cannot pass through
intervening terminals. Detouring one row down works until we reach
the last logical row $a-1$. A detour up from there would compete
with row $a-2$ for board row $2a-3$. We avoid this conflict by
doing only the first, adjacent horizontal pairs on every row.
We collect vertically next. Only the top row of each cell ever
needs a long horizontal call.

\begin{theorem}[Fixed terminals]\label{thm:board}
Let $H_-,W_-\ge2$. Suppose the row and column schedules in
Theorem~\ref{thm:array} have loads at most $H_--1$ and $W_--1$,
respectively. Here the non-crossing matchings may leave terminals
unmatched. Then
\[
 g(a,b)\le T_A+T_B+2\ceil{\log H_+}+2\ceil{\log W_+}.
\]
In particular, for $16\le a\le b$ and $k=ab$,
\begin{equation}\label{eq:board-upper}
 g(a,b)<2\log k-\log a-\log\log a+9 .
\end{equation}
\end{theorem}
\begin{proof}
Set $D_c=\ceil{\log W_+}$ and $D_r=\ceil{\log H_+}$.
Fix a cell of height $m_r$ and width $m_c$, starting in logical
row $i_0$ and column $j_0$. Local indices within the cell start at
zero. All cells perform the following three steps in parallel,
padding shorter collections with idle rounds.

\emph{Pair adjacent columns in one round.}
On every row of each cell call local pairs $(0,1),(2,3),\ldots$
along direct paths of length two. Their interiors are in odd board
columns. Every item now has a copy at an even local column, including
the unpaired last item if $m_c$ is odd (Figure~\ref{fig:detours}).

\emph{Collect vertically in $D_r$ rounds.}
In each even local column use the path collection of
Section~\ref{sec:array} on its $m_r$ logical rows, ending at $i_0$.
For routing, observe that \emph{global} logical column $1$ can
remain idle. It is local column $1$ of the first column of cells,
since $W_-\ge2$. Give each participating logical column $j$ an
odd board column for detours,
\[
 \ell(j)=
 \begin{cases}
  1 & j=0,\\
  2j-1 & j\ge2 .
 \end{cases}
\]
Call adjacent logical rows directly. For a longer call, step
sideways from board column $2j$ to $\ell(j)$, run vertically and
step back. This works even at the right boundary.
The pairs of columns $\{2j,\ell(j)\}$ are disjoint for different
$j$, and simultaneous calls in one column have disjoint row
intervals. Thus all paths are vertex-disjoint. Each interior vertex
is in an odd column or, for a direct call, an odd row.

\emph{Finish horizontally in $D_c-1$ rounds.}
On the top row, the even local columns now hold all the items
of the cell between them. Collect these $\ceil{m_c/2}$ positions
to the first one. Since $m_c\le W_+\le2^{D_c}$ and $D_c\ge1$,
\[
 \ceil{m_c/2}\le\ceil{2^{D_c}/2}=2^{D_c-1},
 \qquad \ceil{\log\ceil{m_c/2}}\le D_c-1 .
\]
The initial pairing and this last collection therefore take at most
$D_c$ horizontal rounds, even for odd widths. Use the transposed detours
$\ell(i_0)$ for the top rows. None has $i_0=1$ because $H_-\ge2$.
Their board row pairs are disjoint, and the horizontal intervals
are disjoint within each row. This proves collection at the
top-left representatives in $1+D_r+(D_c-1)=D_r+D_c$ rounds.

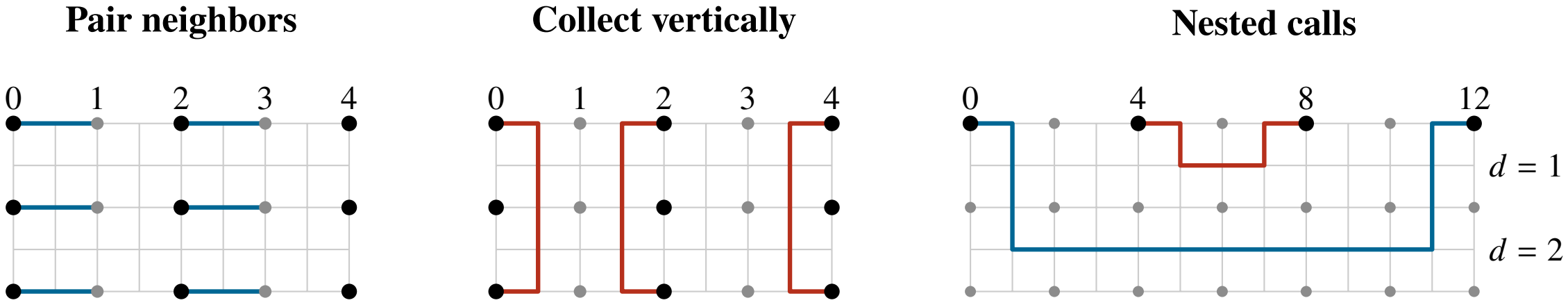
\begin{figure}[!htb]
\centering
\begin{tikzpicture}[x=.4cm,y=.4cm,step=1,font=\footnotesize,
call/.style={MidnightBlue,very thick,line join=round},
late/.style={BrickRed,very thick,line join=round}]
\foreach \off/\labeltext in {0/Pair neighbors,11.5/Collect vertically}{
 \begin{scope}[shift={(\off,0)}]
 \node[font=\small\bfseries] at (4,2.4) {\labeltext};
 \draw[black!20] (0,0) grid (8,-4);
 \foreach \j in {0,...,4} \node[above] at (2*\j,0) {$\j$};
 \ifdim\off pt=0pt
   \foreach \r in {0,-2,-4} \draw[call] (0,\r)--(2,\r) (4,\r)--(6,\r);
 \else
   \foreach \x/\lane in {0/1,4/3,8/7}
     \draw[late] (\x,0)--(\lane,0)--(\lane,-4)--(\x,-4);
 \fi
 \foreach \x in {0,2,...,8} \foreach \r in {0,-2,-4}
    \fill[black!45] (\x,\r) circle(1.7pt);
 \foreach \x in {0,4,8} \foreach \r in {0,-2,-4}
    \fill (\x,\r) circle(2.1pt);
 \end{scope}
}
\begin{scope}[shift={(22.8,0)}]
 \node[font=\small\bfseries] at (7,2.4) {Nested calls};
 \draw[black!20] (0,0) grid (12,-4);
 \draw[call] (0,0)--(1,0)--(1,-3)--(11,-3)--(11,0)--(12,0);
 \draw[late] (4,0)--(5,0)--(5,-1)--(7,-1)--(7,0)--(8,0);
 \foreach \i in {0,2,...,12} \foreach \j in {0,-2,-4}
    \fill[black!45] (\i,\j) circle(1.5pt);
 \foreach \i in {0,4,8,12}{
    \fill (\i,0) circle(2.1pt);
    \node[above] at (\i,0) {$\i$};
 }
 \node[right] at (12,-1) {$d=1$};
 \node[right] at (12,-3) {$d=2$};
\end{scope}
\end{tikzpicture}
\caption{Left and center, a cell of three rows and five columns
starting at logical column $0$. After adjacent calls, black terminals
hold a copy of every item between them. The last vertical round
uses odd board columns $1,3,7$ to bypass intervening terminals.
Right, two nested calls between representatives in board columns
$0,4,8,12$ use different odd rows according to their depths.}
\label{fig:detours}
\end{figure}
\emph{Gossip among representatives.}
In a logical row of representatives put $R_0=2i_0$. For an arc of
nesting depth $d$ joining representatives at board columns $x<x'$,
use board row $y=R_0+2d-1$ and follow the segments
\[
 \begin{aligned}
 (R_0,x)&\longrightarrow(R_0,x+1)\longrightarrow(y,x+1)
 \longrightarrow(y,x'-1)\\
 &\longrightarrow(R_0,x'-1)\longrightarrow(R_0,x').
 \end{aligned}
\]
Even depth-one arcs leave the terminal row, so an unmatched
representative between the endpoints causes no obstruction.
All interiors lie on odd columns or an odd row. Consecutive
representatives are at least $2W_-\ge4$ board columns apart.
Thus $x+1<x'-1$, and the one-step segments at distinct endpoints
remain at least two columns apart. Each endpoint belongs to at
most one arc.

Since $d\le H_--1$, $y\le R_0+2H_--3$. The next representative
row, if present, starts at or below $R_0+2H_-$. Even in the bottom
strip the last board row satisfies $2a-2\ge R_0+2H_--2$.
Nested paths stay strictly between the outer vertical segments
and above the outer horizontal segment. Disjoint arcs have disjoint
column intervals. Thus all row schedules fit. Transposition gives
the column schedules, and reversing collection finishes gossip by
Fact~\ref{fact:time}.

For~\eqref{eq:board-upper} use~\eqref{eq:fit} with $R=a$, $C=b$.
Both $H_-$ and $W_-$ are at least $2^{p-h+1}\ge4$, and subtracting
one leaves at least $\Lambda(p,h)$ in each direction. The calculation
in Theorem~\ref{thm:rect} now applies with $n=k$.
\end{proof}

Appendix~\ref{sec:board-example} gives an alternative that collects
whole rows first, including a schedule for the bottom boundary.
In both constructions row calls between representatives leave and
enter horizontally. The operator paths of~\cite{BKS22} must leave
vertically and enter horizontally. Our estimate concerns spreading
items among fixed terminals and does not impose that orientation or
a prescribed list of pairs.
\FloatBarrier

\section{Lower bounds and limitations}\label{sec:lower}
We adapt the bisection count of Hromkovi\v{c} et al.~\cite[Lemma 4.1]{HKSW95}
and the refinement of Klasing~\cite[proof of Theorem 3.1]{Klasing98}.
Gay~\cite[\S2]{Gay14} considered partitions of the vertex set into
unequal parts in both disjoint-path models. Here we partition the
terminals and bound the number of calls across the cut in each round.
When the number of terminal columns is odd the sides have different
sizes. Keeping both sizes in the count lets us handle these cuts
without discarding a column.

\subsection{Counting across a cut}
\begin{lemma}[Cut count]\label{lem:cut}
Partition the terminals into nonempty sets $X,Y$. Suppose that in
each of $T$ rounds at most $\beta$ pairs have one end on either side.
If gossip completes then
\begin{equation}\label{eq:cut}
 |X||Y|\le \beta\sum_{t=1}^T
     \min(2^{t-1},|X|)\min(2^{T-t},|Y|).
\end{equation}
\end{lemma}
\begin{proof}
For every $(x,v)\in X\times Y$ choose an increasing sequence of calls
taking the item of $x$ to $v$, as in Fact~\ref{fact:time}. The sequence begins in $X$ and ends in $Y$, so it
has a unique first call from $X$ to $Y$. Charge $(x,v)$ to that
call alone, even if the sequence later crosses the cut again.

Fix a charged call in round $t$. Initially a terminal knows one
item. If each terminal knows at most $2^{i-1}$ before round $i$,
then afterwards it knows at most $2^i$, since it has at most one
partner. The endpoint in $X$ therefore contributes at most
$\min(2^{t-1},|X|)$ possible sources. Starting from the endpoint
in $Y$ immediately after the call, we start with one
reachable terminal. Each reachable terminal can add at most one
partner per round, so this count also at most doubles. This gives at most
$\min(2^{T-t},|Y|)$ possible destinations. The product bounds the
number of ordered pairs charged to the call. Summing over calls
and rounds proves~\eqref{eq:cut}.
\end{proof}

To turn the sum into a time bound, scale the cut capacity $\beta$
by the imbalance $|Y|/|X|$. The parameter $K$ below bounds that
scaled capacity and is at least two.

\begin{corollary}\label{cor:closed}
Under the assumptions of Lemma~\ref{lem:cut}, if $|X|\le |Y|=y$ and
$K\ge\max(2,\beta y/|X|)$, then
\[
 T>2\log y-\log K-\log(\log K+8).
\]
\end{corollary}
\begin{proof}
Put $\alpha=\log y$ and $\delta=2\alpha-T$. If $\delta<0$, then
$T>2\log y$, which proves the claim. Assume $\delta\ge0$.

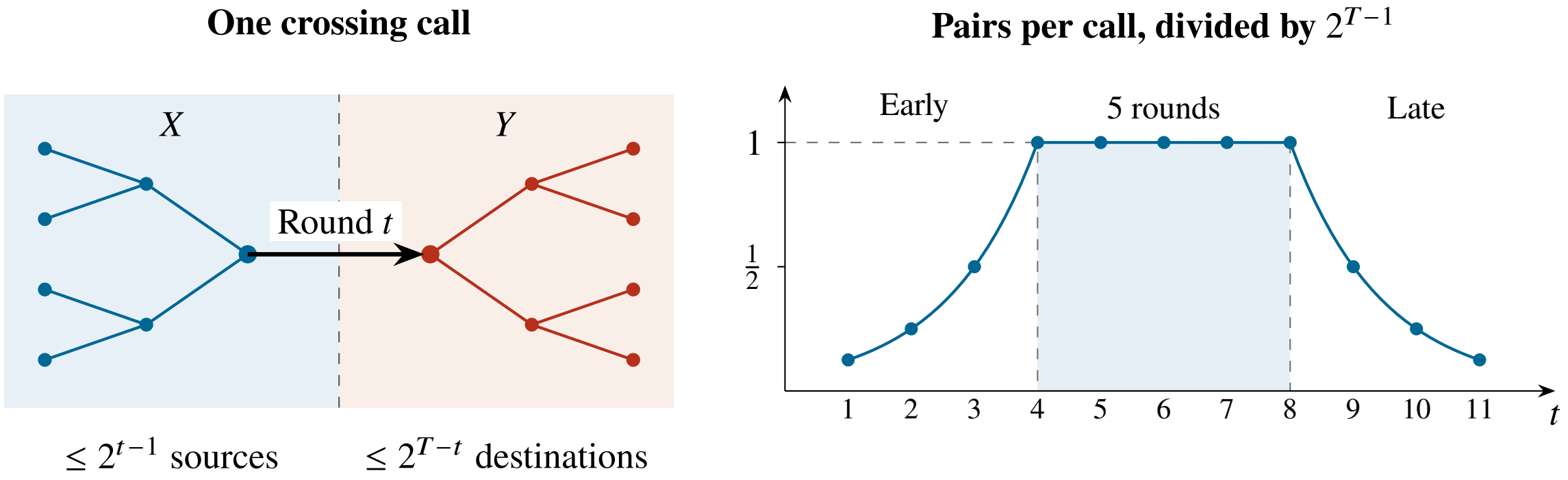
\begin{figure}[!htb]
\centering
\begin{tikzpicture}[x=1cm,y=1cm,font=\small]
\begin{scope}[x=.98cm,y=.68cm]
 \node[font=\small\bfseries] at (2.9,3.25) {One crossing call};
 \fill[MidnightBlue!6] (-.4,-2.18) rectangle (2.9,2.27);
 \fill[BrickRed!6] (2.9,-2.18) rectangle (6.2,2.27);
 \draw[black!65,dashed] (2.9,-2.18)--(2.9,2.27);
 \node at (1.25,1.85) {$X$};
 \node at (4.55,1.85) {$Y$};
 \foreach \x/\sign/\ink in {0/1/MidnightBlue,5.8/-1/BrickRed}{
   \begin{scope}[shift={(\x,0)},xscale=\sign]
   \foreach \y in {-1,1}{
    \draw[\ink,thick] (0,1.5*\y)--(1,\y)--(0,.5*\y)
       (1,\y)--(2,0);
    \foreach \a/\b in {0/1.5,0/.5,1/1}
      \fill[\ink] (\a,{\b*\y}) circle(1.9pt);
   }
   \fill[\ink] (2,0) circle(2.5pt);
   \end{scope}
 }
 \draw[very thick,-Stealth] (2,0)--(3.74,0) node[midway,above=3pt,fill=white,inner sep=2pt] {Round $t$};
 \node at (1.25,-2.83) {$\le 2^{t-1}$ sources};
 \node at (4.55,-2.83) {$\le 2^{T-t}$ destinations};
\end{scope}
\begin{scope}[shift={(7.15,-1.32)},x=.61cm,y=2.4cm]
 \node[font=\small\bfseries] at (6,1.47) {Pairs per call, divided by $2^{T-1}$};
 \fill[MidnightBlue!7] (4,0) rectangle (8,1);
 \draw[black!55,dashed] (0,1)--(4,1)--(4,0) (8,1)--(8,0);
 \draw[-Stealth] (0,0)--(12.2,0) node[below] {$t$};
 \draw[-Stealth] (0,0)--(0,1.23);
 \foreach \y/\lab in {.5/{\frac12},1/1}
    \draw (0,\y)--(-.12,\y) node[left] {$\lab$};
 \foreach \t in {1,...,11}{
   \node[below,inner sep=2pt] at (\t,0) {\scriptsize \t};
   \fill[MidnightBlue] (\t,{min(1,2^(\t-4),2^(8-\t))}) circle(1.8pt);
 }
 \draw[MidnightBlue,thick] plot[domain=1:4,samples=24] (\x,{2^(\x-4)})
   --(8,1) plot[domain=8:11,samples=24] (\x,{2^(8-\x)});
 \node[font=\footnotesize] at (2.05,1.14) {Early};
 \node[font=\footnotesize] at (6,1.14) {5 rounds};
 \node[font=\footnotesize] at (10,1.14) {Late};
\end{scope}
\end{tikzpicture}
\caption{Left, trace a call backwards to its sources and forwards
to its destinations. The branches show possible information flow,
including retention at a terminal. Right, cap each count at $y=128$
with $T=11$. The product reaches $2^{T-1}$ in rounds $4$ through
$8$. The two tails are geometric.}
\label{fig:cut}
\end{figure}
\FloatBarrier
\emph{Where the two caps bind.}
Replacing $|X|$ by $y$ on the right of~\eqref{eq:cut} only
increases the bound. The destination cap stops binding at
$t=T-\alpha$ and the source cap begins to bind at $t=\alpha+1$.
The product therefore has the three ranges shown in Figure~\ref{fig:cut}.
\[
 \min(2^{t-1},y)\min(2^{T-t},y)=
 \begin{cases}
  2^{t-1}y & t<T-\alpha,\\
  2^{T-1}  & T-\alpha\le t\le\alpha+1,\\
  y2^{T-t} & t>\alpha+1 .
 \end{cases}
\]
For Figure~\ref{fig:cut}, $y=128$ and $T=11$ give $\alpha=7$,
so the middle rounds are $4$ through $8$. Dividing the products
by $2^{T-1}=1024$, each tail contributes $1/8+1/4+1/2=7/8$.
The full sum in this example is $1024(5+2\cdot7/8)=6912$.

In general the middle interval contains at most
$(\alpha+1)-(T-\alpha)+1=\delta+2$ integer rounds.
For the early rounds, if $m$ is the last such round,
$\sum_{t=1}^m 2^{t-1}=2^m-1<2^{T-\alpha}$.
Multiplying by $y=2^\alpha$ gives less than $2^T$.
For the late rounds put $j=T-t$. Then $0\le j<T-\alpha-1$,
so the sum of $2^j$ is again less than $2^{T-\alpha}$.
Empty tails contribute zero. Together the three parts sum to less
than $(\delta+2)2^{T-1}+2\cdot2^T=(\delta+6)2^{T-1}$.

\emph{Solving for the time.}
Since $2^T=y^2 2^{-\delta}$, the cut count gives
\[
 |X|y<\tfrac12\beta y^2 2^{-\delta}(\delta+6)
 \quad\Longrightarrow\quad
 2^{\delta+1}<\frac{\beta y}{|X|}(\delta+6)\le K(\delta+6).
\]
Set $z=\log K+8\ge9$, $\delta_0=\log K+\log z$ and
$f(u)=2^{u+1}-K(u+6)$. At $\delta_0$ we have
$2^{\delta_0+1}=2Kz$ and $\delta_0+6=z-2+\log z$. Hence
\begin{align*}
 f(\delta_0)&=2Kz-K(z-2+\log z)=K(z+2-\log z)>0,\\
 f'(u)&=2^{u+1}\ln 2-K\ge K(2z\ln 2-1)>0
 \qquad(u\ge\delta_0).
\end{align*}
Here $\log z<z$ for $z\ge9$ and $18\ln 2>1$.
Thus $f$ is positive throughout $[\delta_0,\infty)$.
Since $f(\delta)<0$, we obtain $\delta<\delta_0$. Subtracting
from $2\log y$ proves the stated bound on $T$.
\end{proof}
\FloatBarrier

\subsection{Consequences for rectangles and boards}
\begin{corollary}\label{cor:laws}
For $16\le R\le C$ and $n=RC$,
\[
 2\log n-\log R-\log(\log R+9)-3
 <\vdp(\Grid{R}{C})<2\log n-\log R-\log\log R+9.
\]
For $16\le a\le b$, $k=ab$, put $F=2\log k-\log a-\log\log a$.
Then
\begin{equation}\label{eq:board-window}
 F-5.81< g(a,b)<F+9 .
\end{equation}
Both lower bounds hold also for edge-disjoint paths with distinct
terminal endpoints.
\end{corollary}
\begin{proof}
In both cases we count the edges crossing a vertical cut. Each
edge carries at most one call per round even in 2EDP.

\emph{Rectangle.}
Take the first $\floor{C/2}$ columns as $X$ and the rest as $Y$.
Then $|X|=R\floor{C/2}$ and $y=R\ceil{C/2}$. Since $C\ge2$,
$n/2\le y\le2|X|$. The cut has $R$ edges, so $K=2R$ suffices
in Corollary~\ref{cor:closed}. Hence
\begin{align*}
 T&>2(\log n-1)-(\log R+1)-\log(\log R+9)\\
  &=2\log n-\log R-\log(\log R+9)-3 .
\end{align*}

\emph{Board.}
Split at $q=\floor{b/2}$ logical columns. The left terminals lie
in board columns at most $2q-2$, the right ones in columns at
least $2q$. Every crossing path uses one of the $2a-1$ edges
between board columns $2q-1$ and $2q$. Again $k/2\le y\le2|X|$,
so $K=4a$ suffices. This gives
\begin{align*}
 T&>2(\log k-1)-(\log a+2)-\log(\log a+10)\\
  &=2\log k-\log a-\log(\log a+10)-4 .
\end{align*}
Since $\log a\ge4$, we have
\[
 \log(\log a+10)-\log\log a
 =\log\left(1+\frac{10}{\log a}\right)
 \le\log(7/2)<\frac{38}{21}<1.81 .
\]
The strict comparison follows from $7^{21}<2^{59}$, which gives
$(7/2)^{21}<2^{38}$. The total loss is thus less than $4+1.81=5.81$.
The upper bounds follow from Theorems~\ref{thm:rect}
and~\ref{thm:board}.
\end{proof}

\paragraph{Savings from crossings.}
For $R=C=M$, substituting $\log M=\tfrac12\log n$ into the lower
bound gives $\tfrac32\log n-\log(\log n+18)-2$.
Since $\log n\ge8$,
\[
 \log(\log n+18)-\log\log n
 =\log(1+18/\log n)\le\log(26/8)<2 .
\]
Thus with $L=\tfrac32\log n-\log\log n$ we obtain
\[
 L-4<\edp(\Grid{M}{M})\le\vdp(\Grid{M}{M})<L+10 .
\]
Both times are $L+O(1)$. Their difference is strictly less than
fourteen, hence at most thirteen by integrality.
Likewise~\eqref{eq:board-window} bounds the saving on a board by
strictly less than $9+5.81=14.81$ rounds, hence at most fourteen.
On a square board $a=\sqrt{k}$, so
\[
 F=2\log k-\tfrac12\log k-(\log\log k-1)
  =\tfrac32\log k-\log\log k+1 .
\]

\paragraph{Short sides below sixteen.}
When $1\le R\le15$ a single row of representatives and ordinary
reflections suffice for a constant-width interval. For
$C\ge\max(R,2)$ we have
\[
 \log R+2\log C-6.7<\vdp(\Grid{R}{C})<\log R+2\log C+5 .
\]
Indeed $C\ge2$ keeps both sides of the cut nonempty.
Apply the rectangle cut above using $2\log n-\log R=\log R+2\log C$
and bound the last logarithm at $R=15$. The rough bound
$\log 15<4$ just misses the required precision. Instead,
$(16/15)^{20}\ge1+20/15>2$ gives $\log 15<4-1/20=3.95$.
Now $12.95^2<168$, so $12.95^{10}<168^5=2^{15}\cdot21^5<2^{37}$.
Taking logs and dividing by ten gives
\[
 3+\log(\log 15+9)<3+\log(12.95)<3+37/10=6.7.
\]

For the upper bound take $A=1$,
$p=\floor{\log\min(2R,C)}$, $B=2^p$ and $S(p,0)$.
Since $B\le2R$ the load $B/2$ fits in $R$ rows.
By Theorem~\ref{thm:array} the time is at most
\[
 p+2\ceil{\log R}+2\ceil{\log(C/B)}
 <2\log R+2\log C-p+4 .
\]
As $\min(2R,C)\ge R$, we have $p>\log R-1$, giving the claim.

\subsection{How much can the line construction improve?}
\begin{corollary}\label{cor:line}
Any $T$ matchings completing gossip on $N=2^T$ points, $T\ge1$,
have at least $N/(2T)$ arcs over the middle gap in some round.
\end{corollary}
\begin{proof}
Take $|X|=|Y|=N/2=2^{T-1}$ in Lemma~\ref{lem:cut}, with $\beta$
the maximum number of arcs over that gap. Since $t-1$ and $T-t$
are both at most $T-1$, neither cap reduces its factor.
Every summand is $2^{t-1}2^{T-t}=2^{T-1}=N/2$.
Thus $N^2/4\le\beta TN/2$, giving $\beta\ge N/(2T)$.
\end{proof}
The ratio of the upper bound of Theorem~\ref{thm:line} to this
lower bound is
\[
 \frac{3N/(T+1)}{N/(2T)}=\frac{6T}{T+1}<6 .
\]
The lower bound permits crossing arcs.

\paragraph{One-way calls.}
If only one endpoint sends information to the other, the cut count
still bounds how many pairs can benefit. Our construction uses
two-way calls both in reversing collection (Fact~\ref{fact:time})
and in merging complementary subcubes at \emph{both} partners
(Lemma~\ref{lem:cube}). We obtain no matching upper bound for
one-way gossip.

\FloatBarrier
\section{Concluding remarks and open problems}\label{sec:conclusion}
The double logarithm comes from the number of representatives that
can share a strip. Distributing the widest reflection over many rounds
lets us increase this number by a factor of order $\sqrt{\log M}$
in each direction on the $M\times M$ grid. The extra representatives
shorten both collection and dissemination, while one exchange along
each coordinate still suffices. The cut count shows why this gain
cannot continue beyond an additive constant in the round count.

The first two questions below are linked. A smaller peak load
would let more representatives fit in the same strips, potentially
reducing the additive constant in the vertex-disjoint upper bound.
A sharper constant could narrow the range of possible savings from
crossings. On the $3\times3$ grid both times are already exactly
five rounds, as Section~\ref{sec:related} explains.

\begin{enumerate}
\item \emph{Line load.} For $N=2^T$ the minimum possible maximum
load of a non-crossing $T$-round schedule lies between $N/(2T)$
and $3N/(T+1)$. Can one determine the leading constant, or show
that it varies with $T$?
\item \emph{The price of crossings.} Can allowing crossings save a
round on infinitely many square grids? The bound of thirteen does
not decide whether the two optima eventually agree.
\item \emph{Other planar graphs.} Can a bounded-degree planar family
exhibit an unbounded difference between the two modes? The strip
construction uses the regular spacing of the grid, whereas the cut
count needs only a bound on simultaneous calls.
\end{enumerate}

\clearpage
\appendix
\pdfbookmark[0]{Appendix}{appendix}
\section*{\centering\LARGE Appendix}
\section{Worked example on a fixed-terminal board}\label{sec:board-example}
Here we give a second way to collect within a cell. It collects
along whole rows and then up the first column, with one round of
overlap at the bottom boundary. We first show how to handle it
in general, then trace the resulting twelve rounds on a $31\times31$
board. The proof of Theorem~\ref{thm:board} is independent of this
alternative.

\subsection{Collecting the bottom row without an extra round}
The last logical row has no free row below it. In round one, send
each of its items to the terminal directly above. This delays
horizontal collection in row $a-2$ by one round, until $D_c+1$.
To keep the total unchanged, we must start column collection in
that same round while leaving row $a-2$ free. We use a balanced
split to control the last pair of positions in each column.
The path collection in Section~\ref{sec:array} would pair the last
position of a five-position column directly with the first.

\paragraph{A balanced collection tree.}
To collect the items of positions $0,\ldots,m-1$ at position zero by
round $D\ge\ceil{\log m}$, split the interval into its first
$\floor{m/2}$ positions and its remaining $\ceil{m/2}$ positions.
Recurse on both parts, stopping at singletons. At a node of depth $d$
with two children, join their first positions in round $D-d$.
The root has depth zero. Denote this schedule by $\Gamma(m,D)$.

For instance $\Gamma(5,3)$ uses
\[
 \underbrace{(3,4)}_{\text{round 1}}\qquad
 \underbrace{(0,1),\ (2,3)}_{\text{round 2}}\qquad
 \underbrace{(0,2)}_{\text{round 3}} .
\]
Delete $(3,4)$ and the remaining calls collect positions $0$ through
$3$, with position $3$ free in round one.

\newtheorem{appendixlemma}{Lemma}[section]
\begin{appendixlemma}\label{lem:balanced}
The calls of $\Gamma(m,D)$ lie in the last $\ceil{\log m}$ rounds up
to $D$. Their intervals are disjoint in each round and the collection
succeeds. For $m\ge2$ the last position participates only in the call
$(m-2,m-1)$. If this call is deleted, collection of positions
$0,\ldots,m-2$ still succeeds, and position $m-2$ participates no
earlier than $D-\ceil{\log m}+2$ in the remaining schedule.
\end{appendixlemma}
\begin{proof}
An interval of length $q$ has children of length at most
$\ceil{q/2}$. Iterating gives length at most $\ceil{m/2^d}$
at depth $d$, since rounding up before halving and rounding up
again gives the same result as a single final rounding.
Thus every internal node has depth at most $\ceil{\log m}-1$.
Intervals at a given depth are disjoint. Each child has collected
its items at its first position when the parent joins those two
positions, by induction from the leaves.

On the rightmost branch an interval of length at least three has
a right child of length at least two. Thus the branch passes through
$\{m-2,m-1\}$. Its call is the only one involving $m-1$, since
only the first position represents this pair higher up the tree.
Deleting that call contracts the pair to $m-2$. If a parent exists
it has depth at most $\ceil{\log m}-2$, so its call involving
$m-2$ is no earlier than $D-\ceil{\log m}+2$. For $m=2$ no call
remains.
\end{proof}

\paragraph{Rows.}
Use the cells, dimensions $m_r,m_c$ and times $D_r,D_c$ from
Theorem~\ref{thm:board}. The bottom band contains both logical
rows $a-2,a-1$ since $H_-\ge2$. Pair them by direct vertical calls
in round one. Row $a-1$ then has no further collection calls.
Use $\Gamma(m_c,D_c)$ in every row $i\le a-3$ of each cell and
$\Gamma(m_c,D_c+1)$ in row $a-2$. The delayed schedule starts
no earlier than $D_c+2-\ceil{\log m_c}\ge2$.
Join adjacent positions directly. For a longer call in row $i$,
step down to board row $2i+1$, across and back up. Simultaneous
row calls occupy disjoint intervals or distinct pairs of board
rows. In round one they use rows at most $2a-5$, above the vertical
calls starting in board row $2a-4$.

\paragraph{First columns.}
In each cell's first logical column $j_0$ use
$\Gamma(m_r,D_c+D_r)$. In the bottom band delete the call
between the last two rows, already combined in round one.
Route every column call one step right, along board column
$2j_0+1$, and one step left. Each cell has width at least two, so
these paths remain in their own cell. Their row intervals in each
column are disjoint within a round. Only endpoints have both
coordinates even.

\begin{figure}[!htb]
\centering
\begin{tikzpicture}[x=.53cm,y=.50cm,font=\small,
   horiz/.style={MidnightBlue,very thick,line join=round},
   vert/.style={BrickRed,very thick,line join=round}]
\foreach \off/\t in {0/1,8.3/2,16.6/3}{
 \begin{scope}[shift={(\off,0)}]
 \node[font=\small\bfseries] at (3,1.2) {Round $\t$\ifnum\t=3\ $=D_c+1$\fi};
 \ifnum\t=3
   \fill[BrickRed!10] (-.4,.35) rectangle (6.4,-2.35);
   \fill[MidnightBlue!10] (-.4,-3.65) rectangle (6.4,-5.35);
 \fi
 \draw[black!20] (0,0) grid (6,-6);
 \ifnum\t=1
   \foreach \x in {0,2,4,6} \draw[vert] (\x,-4)--(\x,-6);
   \foreach \r in {0,-2} \draw[horiz] (0,\r)--(2,\r) (4,\r)--(6,\r);
 \fi
 \ifnum\t=2
   \foreach \r in {0,-2} \draw[horiz] (0,\r)--(0,\r-1)--(4,\r-1)--(4,\r);
   \draw[horiz] (0,-4)--(2,-4) (4,-4)--(6,-4);
 \fi
 \ifnum\t=3
   \draw[vert] (0,0)--(1,0)--(1,-2)--(0,-2);
   \draw[horiz] (0,-4)--(0,-5)--(4,-5)--(4,-4);
 \fi
 \foreach \x in {0,2,4,6} \foreach \r in {0,-2,-4,-6}
   \fill (\x,\r) circle(2pt);
 \draw[black!65] (-.4,-6.5)--(6.4,-6.5);
 \end{scope}
}
\node[above] at (-1.65,.5) {Logical};
\foreach \r/\i in {0/4,2/3,4/2,6/1} \node[left=3pt] at (0,-\r) {$a-\i$};
\node[above] at (24.25,.5) {Board};
\foreach \r/\i in {0/8,2/6,4/4,5/3,6/2} \node[right=5pt] at (22.6,-\r) {$2a-\i$};
\end{tikzpicture}
\caption{The first three rounds in a bottom cell with four rows
and four columns of terminals. In round three the vertical call
uses board column $2j_0+1$ and stops at row $2a-6$. The delayed
horizontal call uses rows $2a-4$ and $2a-3$. Board row $2a-5$
separates the two routes.}
\label{fig:overlap}
\end{figure}
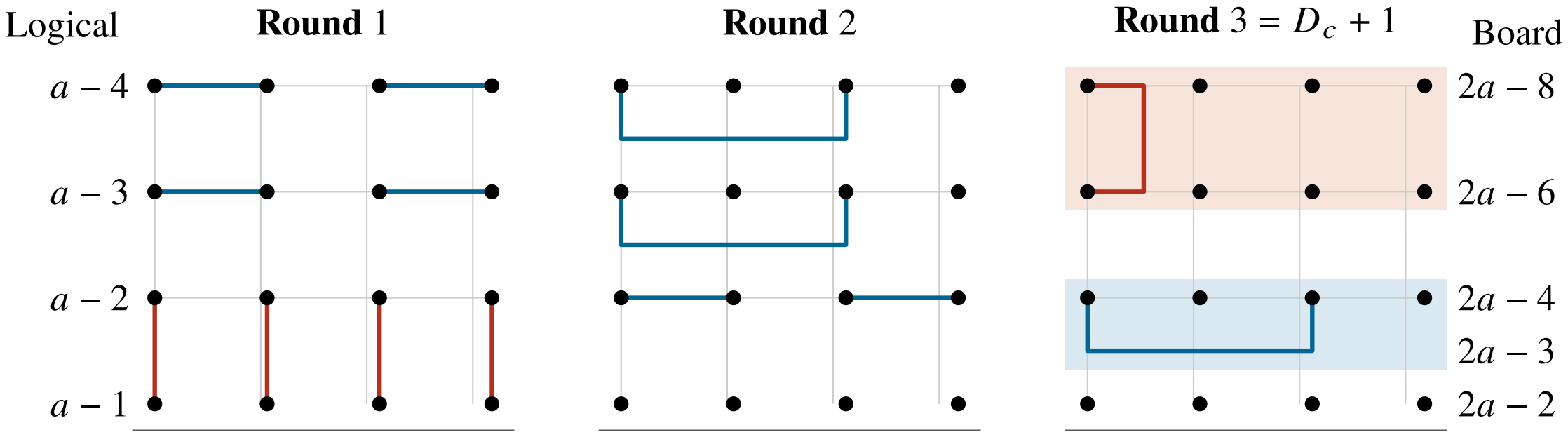

\paragraph{The overlap.}
Column calls begin no earlier than $D_c+1$.
By Lemma~\ref{lem:balanced}, the first remaining column call
involving row $a-2$ is no earlier than
$D_c+D_r-\ceil{\log m_r}+2\ge D_c+2$.
Hence at $D_c+1$ the column paths stop at board row $2a-6$ or
higher, while the delayed row uses only $2a-4$ and $2a-3$
(Figure~\ref{fig:overlap}). The delayed row has therefore finished
when its items are first needed in the column. If $m_r=2$ in the
bottom band, deleting the pair leaves no column calls there.
The top row of that cell finishes by $D_c+1\le D_c+D_r$ since
$D_r\ge1$. Thus this order also achieves the full collection bound.

\subsection{All twelve rounds}
Consider the $31\times31$ board whose $16\times16$ terminals have
even coordinates. Take $p=2$ and $h=1$. The cells each contain
four rows and four columns of terminals. The representative of
cell $(i,j)$ has board coordinates $(8i,8j)$ for $0\le i,j<4$.

Here $D_r=D_c=2$. The bottom band consists of logical rows
$12,13,14,15$, with local indices $0,1,2,3$.
In the main proof we could pair adjacent columns in round one,
collect vertically in columns of local index $0,2$ in rounds two
and three, and finish across the top in round four.
Table~\ref{tab:board} instead traces the row-first order just proved.

\paragraph{Collection.}
In an ordinary row of four terminals the first round uses
$P=\{(0,1),(2,3)\}$ and the second uses $Q=\{(0,2)\}$.
Run these calls in logical rows $0$ through $13$.
Pair rows $14$ and $15$ vertically in round one, then run $P,Q$
in row $14$ in rounds two and three.
At each cell's first column run $P,Q$ on the four local row
indices in rounds three and four, omitting $(2,3)$ in the bottom
band. The remaining call $(0,1)$ there joins logical rows $12$
and $13$, leaving row $14$ free to finish. At the end of round
four every representative knows all sixteen items of its cell.

\paragraph{Representative gossip and reversal.}
In rounds five and six use $S(2,1)$ on the four representatives
in each row. The first matching is $P$, the second
$U=\{(0,3),(1,2)\}$. The inner path of $U$ uses the first odd row
below the representatives and the outer path the third row below.
Both use odd columns one board step inside their endpoints.
Transpose the two rounds for the columns. Reverse rounds one
through four to deliver all $256$ items to every terminal.

\begin{table}[!htb]
\centering\small
\caption{The $31\times31$ board. $P,Q$ act on positions within a
cell in rounds $1$--$4$, and $P,U$ on representatives in rounds
$5$--$8$. Offsets are in board steps from the calling row or column.
The last column counts items at \emph{each} representative after
the round.}
\label{tab:board}
\begin{tabular}{@{}clllr@{}}
\toprule
Round & Phase & Calls & Routing & Items\\
\midrule
1 & Collect & $P$ in rows $0$--$13$, pair $14,15$ & Direct & 2\\
2 & Collect & $Q$ in rows $0$--$13$, $P$ in $14$ & Row $+1$, direct & 4\\
3 & Collect & $P^\ast$ in first columns, $Q$ in $14$ & Column $+1$, row $+1$ & 8\\
4 & Collect & $Q$ in first columns & Column $+1$ & 16\\
\midrule
5 & Rows & $P$ & Row $+1$ & 32\\
6 & Rows & $U$ & Rows $+1,+3$ & 64\\
7 & Columns & $P$ & Column $+1$ & 128\\
8 & Columns & $U$ & Columns $+1,+3$ & 256\\
\midrule
9 & Disseminate & Repeat round 4 & Column $+1$ & 256\\
10 & Disseminate & Repeat round 3 & Column $+1$, row $+1$ & 256\\
11 & Disseminate & Repeat round 2 & Row $+1$, direct & 256\\
12 & Disseminate & Repeat round 1 & Direct & 256\\
\bottomrule
\end{tabular}

\smallskip
$P^\ast$ omits the pair $(2,3)$ in the bottom band only.
\end{table}
\FloatBarrier

\section{Scope of the formal check}\label{sec:verification}
A proof assistant verified both bounds in Corollary~\ref{cor:laws}
for rectangles and fixed-terminal boards. In particular, for every
$M\ge16$ and $n=M^2$, writing $L=\tfrac32\log n-\log\log n$, it verified
\[
 L-4<\edp(\Grid{M}{M})\le\vdp(\Grid{M}{M})<L+10.
\]
The checks include the resulting limits of thirteen rounds saved
on a square grid and fourteen on a fixed-terminal board.

The upper-bound checks cover the line schedules of
Theorems~\ref{thm:line} and~\ref{thm:tree}, the strip embedding,
the array construction and Theorem~\ref{thm:rect}.
For~\eqref{eq:board-upper} the proof uses the order of
Section~\ref{sec:board}. After adjacent pairs it collects vertically
in every logical column except column $1$ and finishes horizontally
in every logical row except row $1$. The paper omits redundant calls,
keeping only even local columns for the vertical stage and cell
tops for the horizontal finish.

The formal argument for~\eqref{eq:board-upper} bounds the maximum
routing level of the representative matchings. For perfect
matchings this equals the load minus one. With unmatched
terminals, an innermost arc can skip a terminal. The formal level
then need not be zero. Theorem~\ref{thm:board} treats this case
directly using nesting depth. This extension and the alternative
collection in Appendix~\ref{sec:board-example} are separate hand proofs.

The lower-bound checks cover Lemma~\ref{lem:cut} and
Corollaries~\ref{cor:closed}--\ref{cor:line}. They include the
grid and board cut capacities in the edge-disjoint model and the
middle-gap bound even when arcs may cross. The proofs contain
no admitted lemmas.

\section*{Acknowledgment}
I thank Dr.~Dana Richards for introducing me to gossiping problems.

\section*{Research provenance}
Semiqlassical's Jellifish AI working under human direction contributed to the construction,
proofs, checks and preparation of this draft.
\bibliography{refs}
\end{document}